\documentclass[conference]{IEEEtran}
\IEEEoverridecommandlockouts

\usepackage{thmbox} 
\newtheorem[M, bodystyle=\normalfont\noindent]{definition}{Definition}

\newtheorem[M, bodystyle=\normalfont\noindent]{problem}{Problem}

\usepackage[ruled,vlined,shortend, linesnumbered]{algorithm2e} 
\usepackage{amssymb}

\usepackage{cite}
\usepackage{amsmath,amssymb,amsfonts}

\usepackage{graphicx}
\usepackage{textcomp}
\usepackage{xcolor}
\usepackage[utf8]{inputenc}
\usepackage{newunicodechar}
\newunicodechar{−}{\textminus}
\usepackage{bm}
\usepackage{tabularx} 
\usepackage{float}
\usepackage{mdwlist}
\usepackage{booktabs}
\usepackage{color}

\usepackage{amsthm,amssymb}
\usepackage{amsmath}
\usepackage[font=small]{caption}
\usepackage[skip=3pt]{subcaption}
\usepackage{multirow}
\usepackage{mathrsfs}
\usepackage{amsbsy}
\usepackage[mathscr]{eucal} 
\usepackage[flushleft]{threeparttable}
\usepackage[hidelinks]{hyperref}
\usepackage{comment}
\usepackage{paralist}
\usepackage{pifont}

\usepackage{bbding} 

\usepackage{wrapfig}

\usepackage{enumitem}
\usepackage[protrusion=true,expansion=true]{microtype}
\pdfoutput=1
\usepackage{circuitikz}
\usepackage{tikz}

\newcommand*\filledcircle[1]{%
  \tikz[baseline=(char.base), scale=0.8, transform shape]{%
    \node[shape=circle, draw=black, fill=black,
    text=white, inner sep=1.2pt] (char) {#1};}%
}

\def\BibTeX{{\rm B\kern-.05em{\sc i\kern-.025em b}\kern-.08em
    T\kern-.1667em\lower.7ex\hbox{E}\kern-.125emX}}

\newcommand{\hide}[1]{}

\newcommand{\bit}{\begin{compactitem}}
\newcommand{\eit}{\end{compactitem}}
\newcommand{\ben}{\begin{compactenum}}
\newcommand{\een}{\end{compactenum}}

\begin{document}

\title{ 
Sparse Optimization for Targeted Demand Response Planning under Capacity-Driven Reliability Risks
}

\author{Swadesh Vhakta$^1$,  Denis Osipov$^2$,  Reetam Sen Biswas$^3$,  Arturo Bretas$^4$, Seyyedali Hosseinalipour$^1$, and Shimiao Li$^1$\\
\thanks{Authors are with $^1$University at Buffalo--SUNY; $^2$New York Power Authority; $^3$GE Vernova Advanced Research; $^4$Sandia National Laboratories.
}
\\

}

\maketitle

\begin{abstract}
	When anticipated future operating conditions reveal insufficient generation or operating reserve capacity to maintain grid reliability, flexible loads participating in demand response (DR) can help mitigate the resulting capacity-driven reliability risks.
To enable targeted provisioning of such demand-side flexibility, this work presents a \textit{sparse optimization} model that efficiently identifies a small set of strategically selected load locations and their required curtailment capacities to maintain AC feasibility while, when needed, enforcing \textit{post-contingency steady-state frequency security} through steady-state droop-response modeling.
The sparse decision model informs proactive DR planning, by answering: ``\textit{Where and how much demand-side flexibility should be provisioned in advance to address anticipated capacity-driven reliability risks and contingency-specific corrective-support needs?}''
The resulting recommendations provide targeted guidance for future DR enrollment and demand-side operating reserve preparation.
Experiments conducted across over 3,400 test scenarios under N-1 generator contingencies and high demand demonstrate that sparse DR can can lead to 6x-90x fewer required resource locations to enforce reliability,
without sacrificing DR efficiency compared with a non-sparsity-promoting baseline model (i.e., a continuous DR problem with a quadratic curtailment-minimization objective).
In a representative stressed 1,354-bus test scenario under an N-1 generation contingency, the proposed sparse model identifies only 8  operating reserve supplier needed, compared with 553 needed using the non-sparse baseline.


{Open-source code} is available at {\color{blue}\url{https://github.com/ohCindy/SparseAct-Grid }}

\end{abstract}

\begin{IEEEkeywords}
Demand response, 
frequency security, load curtailment, operating reserve, 
reliability, sparse optimization.
\end{IEEEkeywords}

\section{Introduction}
\label{sec:Introduction}
Electrical load growth, driven in part by increasing electrification and the rapid expansion of data centers,  is outpacing the expansion of generation and transmission
capacity needed to maintain reliable grid operation. The magnitude of this load growth is reflected in 
NERC's 2025 long-term reliability assessment, which reports an increase of more than 224~GW in the 10-year summer peak forecast, the steepest rise since tracking began in 1995~\cite{nerc_ltra25}.
Beyond the challenges posed by growing electricity demand, the 
increasing penetration of inverter-based resources (IBRs) and the 
rapid expansion of data centers can further strain grid reliability 
by reducing system inertia and available operating reserves, 
respectively~\cite{inertia2016}. The combined effects of these 
trends make power grids more vulnerable to equipment failures (e.g., 2025 Chile Blackout \cite{ChileBlackout-2025}), extreme events (e.g., the 2025 New York Tri-area outage during summer heat wave~\cite{NYSDPS2025Reliability}), and cyberattacks\cite{grid-security-Vyas}.

Load reduction is typically the last resort for addressing capacity-driven reliability risks. System operators are increasingly leveraging demand-side flexibility through demand response (DR) programs, in which flexible loads are enrolled and prepared to curtail their consumption when needed.
In New York State, according to NYISO's 2024 annual report \cite{nyiso2024demandresponse}, a total of 20,175 resources were enrolled in DR programs as of July 31, 2024, capable of providing 1,487.9~MW of demand response, equivalent to 5.1\% of the 2024 Summer Capability Period peak demand of 28,990~MW.
A representative DR program considered in this paper is NYISO's Special Case Resource (SCR) Program~\cite{nyiso_scr_2022}, in which enrolled flexible loads offer their load-reduction capability as Unforced Capacity (UCAP) in the Capacity Market and are obligated to respond when called upon during NYISO-declared events.

Beyond their role above, demand-side resources are increasingly being leveraged as providers of operating reserves to restore reliable operation following contingencies.
The challenge of large load growth, such as data centers, is placing increasing pressure on ISOs to procure additional operating reserves \cite{longfei2025_ercot}, which can come at the expense of network utilization and market efficiency \cite{senbiswas2026_em}.
Demand-side flexibility offers a complementary source of operating reserves, reducing reliance on supply-side resources alone.
Per NYISO policy \cite{operatingreserve-back-nyiso}, eligible demand-side resources can provide 10-minute spinning, 10-minute non-synchronized, and 30-minute reserve products.
Following generation contingencies, for instance, 10-minute reserves are required to replace lost capacity, while 30-minute reserves are needed to restore the 10-minute reserve capacity in preparation for subsequent events.
Under NYISO operating reserve requirements \cite{operatingreserve-back-nyiso}, the New York Control Area (NYCA) must maintain a minimum of $A/2$ of 10-minute spinning reserve, $A$ of total 10-minute reserve, and $2A$ of 30-minute reserve, with $A$ denoting the most severe NYCA operating capability loss (i.e., the largest supply contingency in MW).
More recently, NYISO's ongoing Dynamic Reserves initiative \cite{dynamicreserves-nyiso} seeks to extend these existing static reserve requirements to an adaptive framework in which both reserve requirements and their geographical allocation are adjusted according to prevailing system conditions.

Various DR optimization frameworks have been developed, ranging from continuous and mixed-integer formulations to data-driven methods, optimizing the location and amount of load reductions across a predetermined set of enrolled demand-side resources.
Among these approaches, continuous optimization formulations with curtailment-minimization objectives are widely adopted~\cite{loadcurtail-pso-gwo,loadsheddingrelaxation2008,computationalcomparison,loadsheddingblackout,LoadSheddung-DG}.
Such formulations may implicitly promote a certain degree of sparsity, although sparsity is neither an explicit optimization objective nor directly controllable.
When DR optimization needs to account for discrete operational or market features (e.g., activation costs, discrete bidding levels, and mutually exclusive location choices), mixed-integer programming (MIP) formulations are commonly adopted, encompassing DC-constrained mixed-integer linear programming (MILP)~\cite{DRMILP-I,DRMILP-II} and AC-constrained mixed-integer nonlinear programming (MINLP)~\cite{DRMILNP-I,DRMILNP-II}.
While MIP formulations can explicitly model resource selection and control participant cardinality, they incur high combinatorial complexity, especially when coupled with nonlinear AC constraints.

Whereas, these existing approaches primarily decide the optimal dispatch of already-enrolled demand-side resources.
When used to inform flexible load provisioning, conventional curtailment-minimization formulations may distribute the required flexibility across a large number of load locations, providing less targeted guidance for future resource enrollment.
For planning purposes, sparse recommendation is particularly desirable, as it enables the identification of a small set of strategically important load locations and the required flexibility at each location.

To this end, this paper presents a sparse optimization framework that identifies a minimal set of critical load locations and their minimum necessary reductions to maintain AC feasibility and frequency security under given adverse operating conditions. The proposed framework builds on our prior studies of sparse recommendations for power-system reliability \cite{SparseFeas, SparseFeas-Freq, SparseFeas-MP, SparseFeas4DNet, SparseFeas4TnDNet, SparseFeas-voltage} and, in particular, extends our frequency-aware sparse optimization framework~\cite{SparseFeas-Freq} by integrating flexible load reduction as the planning decision. To our knowledge, we make two technical contributions that have not yet been addressed in existing DR optimizations:

\noindent \filledcircle{1} \textbf{Explicit sparsity promotion in continuous DR optimization}: The proposed method informs
future DR enrollment targets and operating reserve preparation
by answering question:  \textit{Given the maximum curtailment capability at potential loads, what is the minimum number of load locations that should be targeted for DR enrollment or demand-side operating reserve preparation, and how much flexibility is needed at each load to mitigate reliability risks for the specific operating scenario?
}

\noindent \filledcircle{2} \textbf{Joint consideration of AC feasibility and post-contingency frequency security in DR optimization}: 
We introduce frequency-aware AC constraints into steady-state DR optimization to jointly ensure post-contingency frequency security alongside AC network balance and voltage limits.
This formulation enables targeted provisioning of demand-side operating reserves to meet contingency-specific restoration needs, such that the post-contingency frequency equilibrium following primary (droop) response satisfies frequency security requirements.

\begin{figure}[t]
    \begin{subfigure}[b]{0.49\linewidth}
        \centering
        \includegraphics[width=1.0\linewidth]{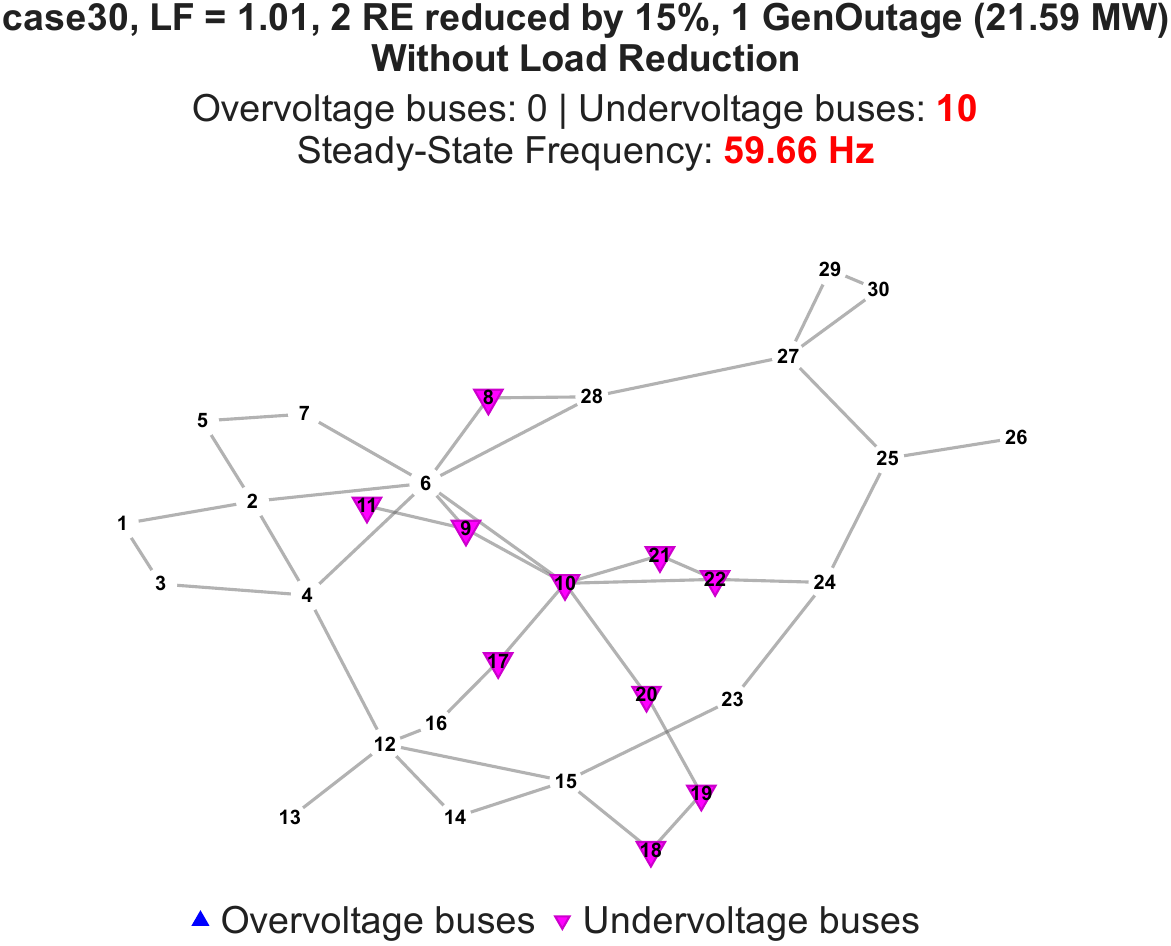}
        \caption{}
        \label{fig:case30_dense}
    \end{subfigure}
    \begin{subfigure}[b]{0.49\linewidth}
        \centering
        \includegraphics[width=1.1\linewidth]{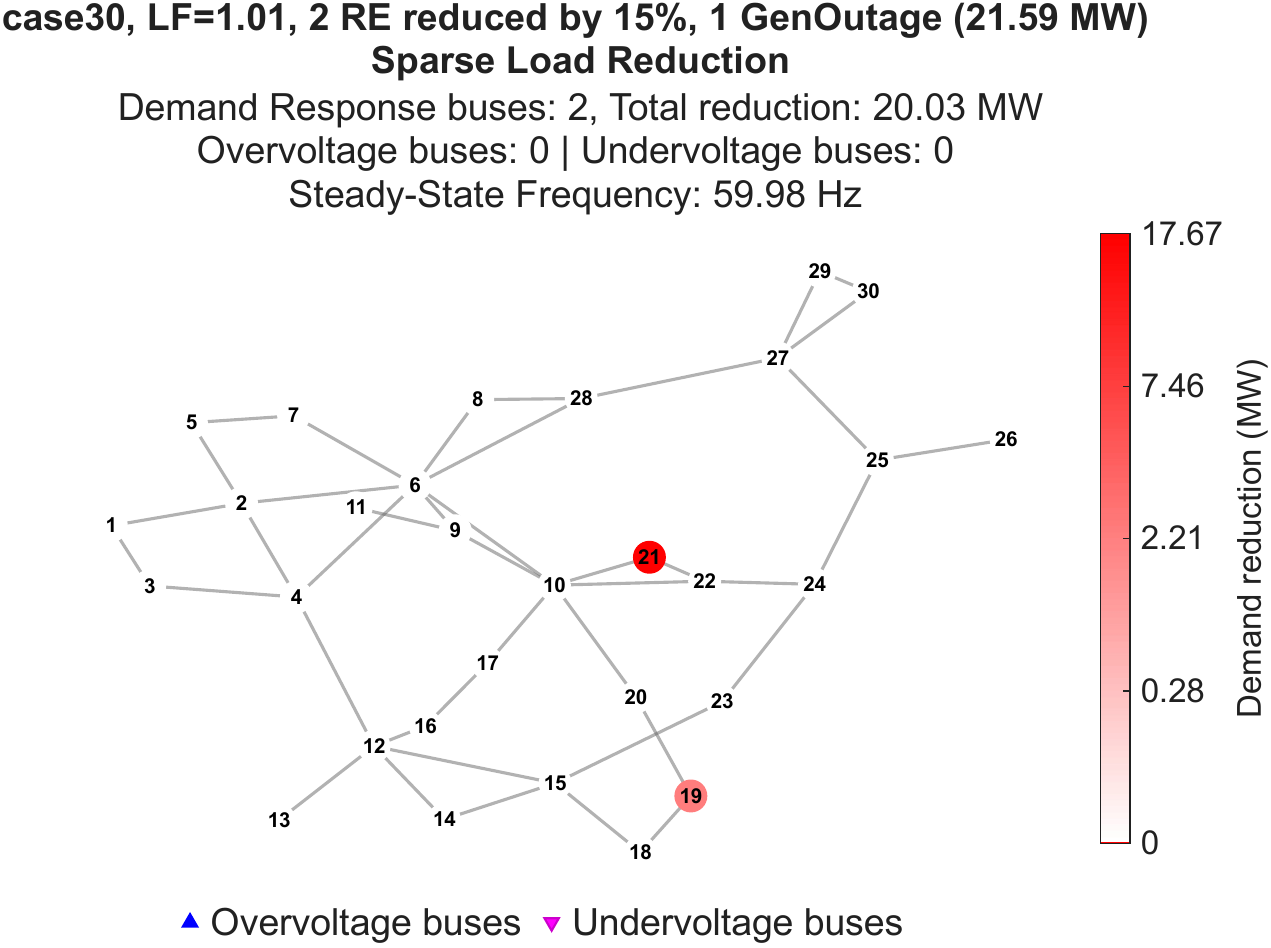}
        \caption{}
        \label{fig:case30_sparse}
    \end{subfigure}
    \caption{\texttt{Case30}.
    (a) \textit{Identification of operational risk:} In a stressed operating condition, characterized by a 1\% increase in load and a 15\% reduction in the output of two intermittent generation units, a generator trip at bus 22 causes the steady-state frequency to drop below the allowable limit (59.7 Hz) and results in undervoltage violations at 10 buses. These results are obtained without PV/PQ switching, which, if considered, may further deteriorate the voltage profile.
(b) \textit{Sparse DR recommendations for proactive planning:} For the considered generator contingency, our framework identifies two critical load locations (buses 19 and 21) requiring a total curtailment of 20.03 MW to restore system reliability and post-contingency frequency security. This result provides actionable guidance on \textit{where} and \textit{how much} demand-side flexibility should be available as operating reserves, assuming a maximum curtailment capacity of $\alpha^{\max}=100\%$ at each load.}
    \label{fig:motivation}
    \vspace{-4mm}
\end{figure}

Fig.~\ref{fig:motivation} illustrates this application through an example.


 This work further evaluates curtailment efficiency,  scalability (speed) as well as the trade-off between sparsity and curtailing capacity,  by studying dense and sparse recommendations across different-sized test systems ranging from 30 to 1354 buses, under N-1 generator outages and high demand scenarios, and varying maximum curtailment capacity levels  ranging from 20\% to 100\%. Results across 3,435 scenarios show that sparse load reduction  requires, on average, 6x-90x fewer participants than dense load reduction while achieving comparable total curtailment. These results indicate that our proposed method can inform DR planning by identifying which flexible loads to enroll or prepare, and how much each should curtail, to ensure reliability under anticipated adverse conditions.

\section{Background}
\label{sec:bkg}

\subsection{Frequency-Aware Sparse Optimization}
\label{sec: frequency Aware Sparse Optimization} 

\begin{figure}
  \centering
  \begin{subfigure}[b]{0.49\linewidth}
    \centering
    \includegraphics[width=\linewidth]{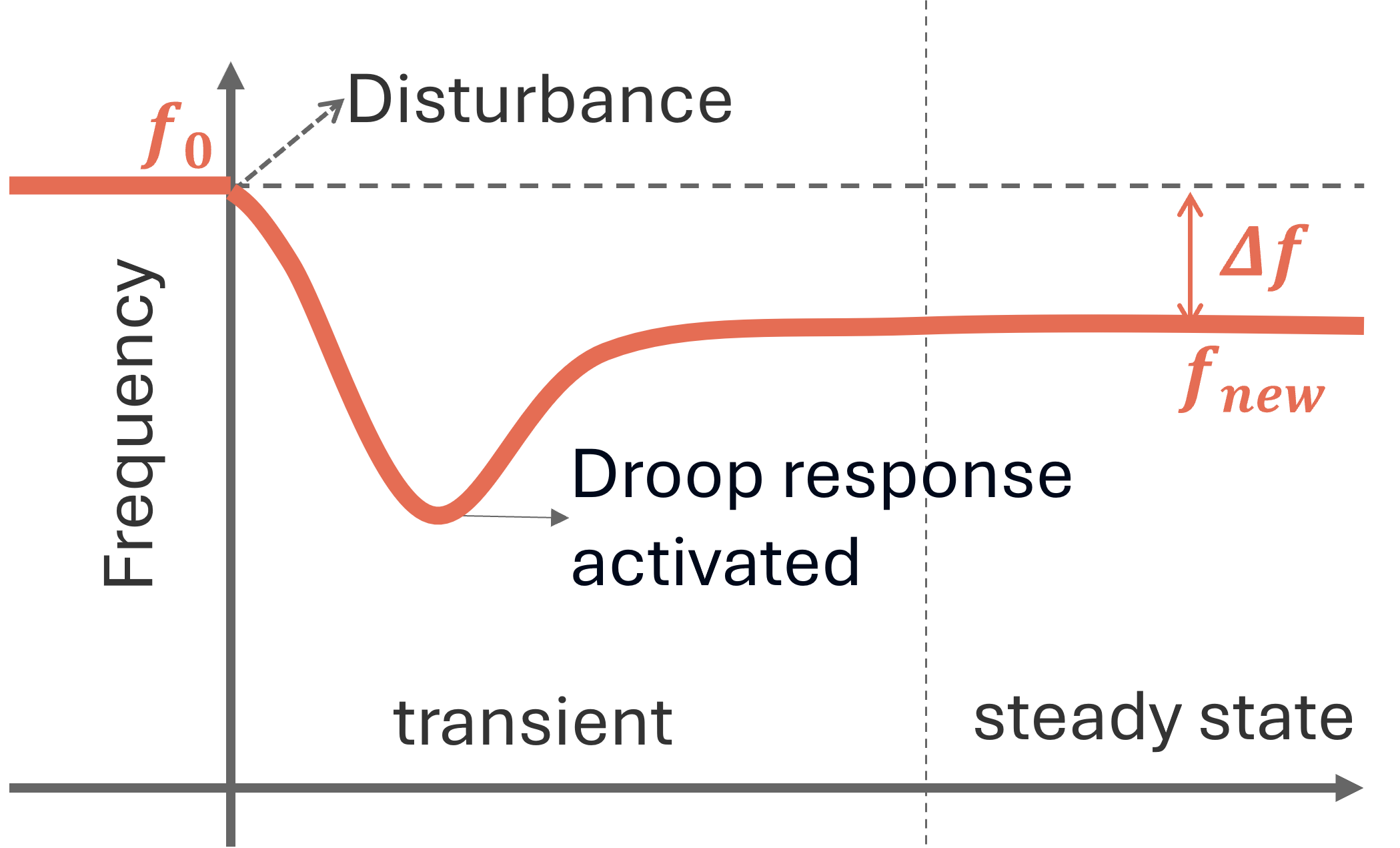}
    \caption{}\label{fig: freq curve}
  \end{subfigure}
  \hfill
  \begin{subfigure}[b]{0.49\linewidth}
    \centering
    \includegraphics[width=\linewidth]{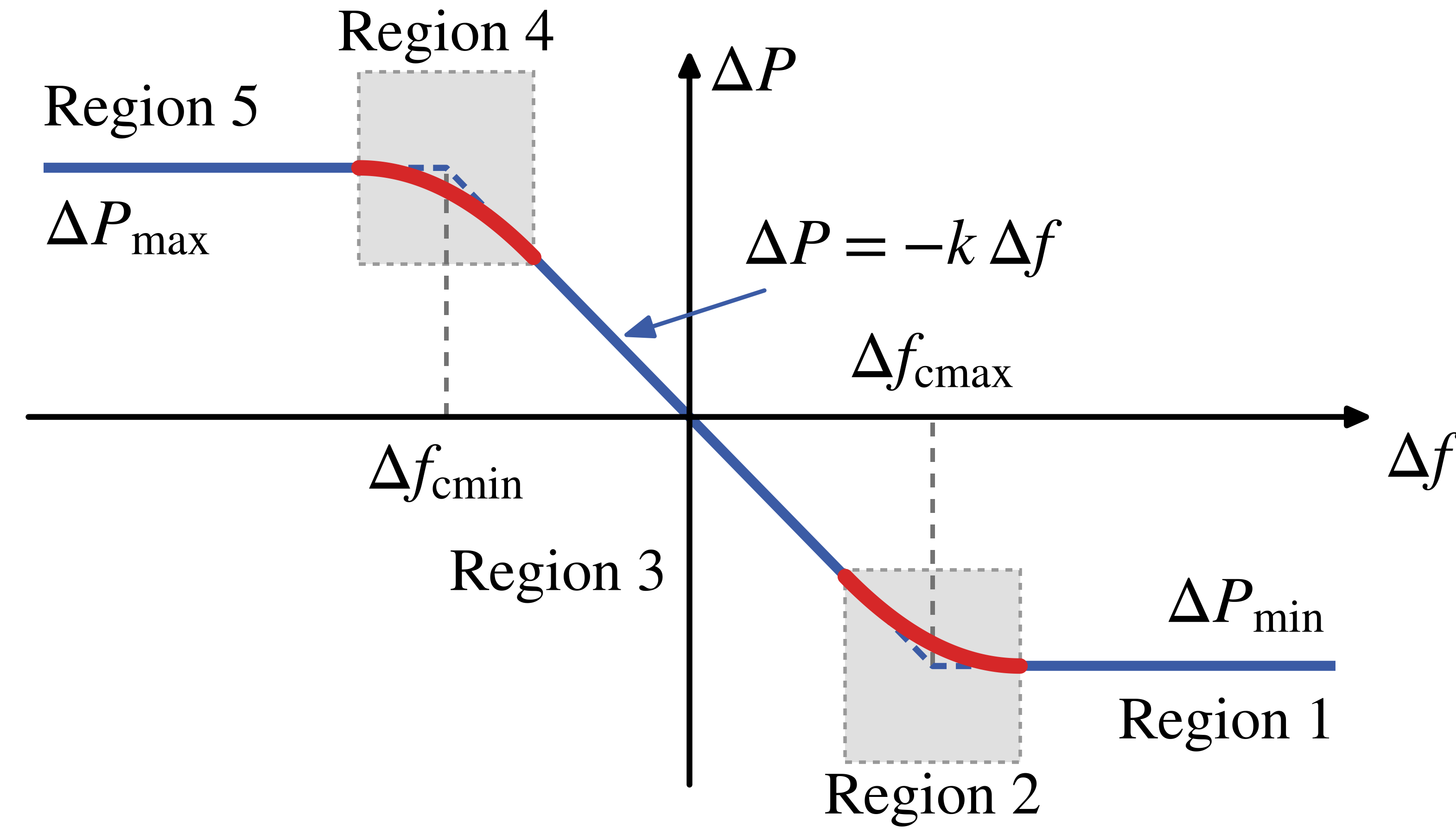}
    \caption{}\label{fig: droop curve}
  \end{subfigure}
  \caption{Illustration of frequency-aware steady-state modeling in~\cite{SparseFeas-Freq} in our prior work:
(a) Evolution of the system frequency following a disturbance,
highlighting the steady-state frequency deviation $\Delta f$
after the primary frequency response.
(b) Generator droop-response characteristic relating $\Delta f$
to the corresponding adjustment in generator active power output
$\Delta P_j$, with quadratic relaxation of the transitions
between the linear and saturated operating regions.
Together, these models enable the incorporation of post-contingency
steady-state frequency security into the sparse optimization
framework without explicitly modeling transient frequency dynamics.}
  \label{fig: droop response}
  \vspace{-4mm}
\end{figure}

Regular steady-state models usually cannot reveal frequency information, which is a key indicator to assess grid stability. 
To address this limitation while enabling fast pre-screening and effective mitigation of grid instability risks, our recent work proposes a frequency-aware sparse optimization framework~\cite{SparseFeas-Freq}, incorporating frequency response (droop) characteristics into the steady state system model (Fig.~\ref{fig: droop response}) to identify a small number of critical power-deficient locations where compensations can be made to restore power balance and frequency.
Building on this frequency-aware sparse optimization framework, the present work considers flexible load reduction as the planning decision, shifting the focus from identifying generic resource compensations to determining \textit{where} and \textit{how much} demand-side flexibility should be prepared in advance to ensure system reliability and frequency security.


\subsection{Circuit-Theoretic Modeling of Power Grid}\label{bkg: ckt formulation}


Our sparse optimization framework adopt a circuit-theoretic modeling of power grid constraints.
The foundation of the
circuit-theoretic framework lies in constructing an aggregated
equivalent circuit of the power grid, and leveraging heuristics from circuit simulation and SPICE-based techniques\cite{sparsePFref15-spice} to efficiently solve macroscopic power grid engineering problems. Instead of defining state variables ($|V|,\delta$) under polar coordinate and writing power balance equations, this framework models each component within the power grid as an equivalent circuit characterized by its current-voltage (I-V) relationship under rectangular coordinate.  The I-V relationship can represent both transmission and distribution grids without loss of generality and existing works have explored its application in power flow analysis \cite{sugar-pf}\cite{sugar-pf-Amrit}, state estimation \cite{SUGAR-SE-Li, convexSE-LAV-Li, ckt-GSE}, and optimal power flow analysis \cite{sparsePFref12-SUGAR-opf}. Under circuit-theoretic modeling, power system's network constraints are characterized by Kirchhoff's Current Law (KCL) equations using modified nodal analysis. For computational analyticity, the complex functions are split into real and imaginary parts. 

\section{Sparse Load Reduction}

\label{sec:Frequency-Voltage regulated Sparse Load Reduction}

In frequency-aware sparse optimization the corrective action variable/decision is compensating injection, which can be interpreted as introducing a new power supplier or energy storage at that location. This paper extends this problem to DR optimization by considering targeted reductions in a 
small subset of flexible loads as the planning decision.

\subsection{Sparse Load Reduction}
\label{subsec: sparse load reduction}
Let us define the planning decision $\alpha_d\in[\alpha_{d}^\text{min},\alpha_{d}^\text{max}]$ as the percentage of load reduction at a flexible load $d$ participating in the DR program. This decision reduces the expected real and reactive power demands $(P_d, Q_d)$ by $(\alpha_dP_d, \alpha_dQ_d)$ while keeping the power factor unchanged. We then formulate our sparse load reduction problem in \textit{Problem~\ref{prob: sparse load reduction}} to identify a small set of load locations and their required curtailments to ensure AC feasibility and, optionally, post-contingency frequency security by integrating primary frequency response:

\begin{problem}[Sparse Load Reduction]
\label{prob: sparse load reduction}
\begin{align}
    \min_{\bm{x}} \quad  &\tfrac{1}{2}\sum_{d\in \bm{\mathcal{D}}}\alpha_d^2\left(P_{d}^2+Q_{d}^2\right) + \underbrace{\sum_{d\in \bm{\mathcal{D}}} c_d\,\alpha_d\sqrt{P_{d}^2+Q_{d}^2}}_{\text{promotes sparsity}} \\
    \text{s.t.} \quad 
    &\text{network balance: } g_i(\bm{v}, \bm{\Delta P}, \bm{\alpha}) = 0, \quad \forall i \in \bm{\mathcal{N}} \\
    &\text{VAR capacity: } Q_j^{\text{min}}\leq Q_{j} \leq Q_j^{\text{max}}, \forall j \in \bm{\mathcal{G}}\label{eqn:VAR capacity}\\
    &\text{voltage bounds: } V_i^{\text{min}}\leq |V_{i}| \leq V_i^{\text{max}}, \forall i \in \bm{\mathcal{N}}\\
    &\text{curtailing capacity: } \alpha_d^{\text{min}}\leq \alpha_{d} \leq \alpha_d^{\text{max}}, \forall d \in \bm{\mathcal{D}}\\
    &\text{droop response: } \Delta P_j = F_j(\Delta f), ~~~\forall j \in \bm{\mathcal{G}}_{\text{sync}}
    \label{eqn:droop response}\\
    &\text{freq. security: } \Delta f_{\min} \leq \Delta f \leq \Delta f_{\max}
    \label{eqn:freq boound}
\end{align}
\end{problem}

\noindent where $\bm{x}=[\bm{v},\bm{\alpha},\bm{\Delta P},\Delta f,\bm{Q}]$ 
collects the optimization variables (i.e., bus voltages $\bm{v}$, 
load curtailment fractions $\bm{\alpha}$, generator real-power adjustments 
due to droop response $\bm{\Delta P}$, steady-state frequency deviation $\Delta f$, 
and generator reactive-power outputs $\bm{Q}$). The objective function of \textit{Problem~\ref{prob: sparse load reduction}} 
is to limit the magnitude of load reductions while 
promoting sparsity in the selection of participating loads. 
The formulation imposes reactive power (VAR) capacity limits 
through~\eqref{eqn:VAR capacity} on all generators, including 
both synchronous and inverter-based generators (e.g., solar PV). 
 And, we apply the droop-response constraint in~\eqref{eqn:droop response} 
only to assumed synchronous generators, as intermittent 
non-synchronous generators are realistically assumed to operate at their 
maximum available real power output under severe weather 
conditions, leaving no headroom to provide upward 
frequency response through virtual droop control.

\textbf{Curtailing capacity bounds: } 
The sparse formulation above requires pre-defined bounds $\alpha_d^\text{min}$ and $ \alpha_d^\text{max}$ characterizing the minimal and maximal flexibility level at each load $d$.  A natural choice is
$\alpha_d^{\min}=0$, allowing some  locations to remain unselected. For the maximum reduction percentage $\alpha_d^{\max}$, a practical
program-based estimate can be obtained from the enrolled DR
capacity of the resource.
Taking the NYISO SCR program as an example,
 a \textit{pre-hoc} estimate can be:
\begin{equation}
    \alpha_d^{\max} 
    \approx \frac{\text{Declared Value$_d$}}{\text{(net) ACL}_d}
    \label{eq:alphamax_scr}
\end{equation}
where \textit{Declared Value} denotes the registered amount of load-curtailment capacity in the program; and
(net) $\text{ACL}_d$ denotes the effective Average Coincident Load which is the peak load baseline value for location $d$, constructed from historical peak-period data. Per NYISO standard~\cite{nyiso_scr_2022}, ACL is calculated as the average of 
a resource's 20 highest hourly loads that occurred during the Load Zone's top~40 peak hours in the prior
equivalent Capability Period. 
NYISO requires that Declared Value cannot exceed the resource’s (net) ACL, which ensures $\alpha_d^{\max}\leq 1$. 
Furthermore, the limiting case of $\alpha_d^{\max}=100\%$  corresponds to zero Committed Maximum Demand (CMD), i.e., the resource commits to be able to reduce its consumption entirely to zero when called upon during an event.


Nevertheless, the estimate in~\eqref{eq:alphamax_scr} is approximate 
and independent of any specific event window. In particular, 
the ACL represents a historical peak-load baseline that may 
not accurately reflect the resource's expected demand during 
the actual event hours. Moreover, the Declared Value is set 
at initial enrollment and, under incremental ACL rules, may 
be increased only when total load rises by more than $30\%$. 
Such an increase is permitted only once per Capability Period, 
after which the updated value must remain unchanged for the 
applicable months.
To better account for the resource's expected demand during 
a specific event, once the event window is known, an 
\textit{event-specific/ad-hoc} estimate can instead be obtained as:
\begin{equation}
    \alpha_d^{\max}(t) 
    \approx \text{min}\left(\frac{\text{DeclaredValue$_d$}}{\text{(adjusted) CBL}_d(t)}, 1\right)
    \label{eq:alphamax_scr-adhoc}
\end{equation}
where the adjusted Customer Baseline Load (CBL)  estimates the load that resource $d$ would have consumed during  event hour $t$ without any load curtailment, and thus serves as  a proxy of $P_d$ in \textit{Problem~\ref{prob: sparse load reduction}}. The CBL is calculated from the resource's historical load 
profiles over the corresponding event hours and may be further weather-adjusted using the resource's actual usage measured prior to the event.

\textbf{Sparse solution pattern: } The linear term  $\sum_{d\in \bm{\mathcal{D}}} c_d\,\alpha_d\sqrt{P_{d}^2+Q_{d}^2}$ in the objective function of \textit{Problem~\ref{prob: sparse load reduction}} serves to promote strong sparsity in solution $\bm{\alpha}$. 
Since the load reduction 
decisions do not allow for increases in demand, i.e., 
$\alpha_d^\text{min}\geq 0$ for all $d\in\bm{\mathcal{D}}$, 
the curtailment fractions $\alpha_d$ are always non-negative. 
Consequently, we have 
$\sum_{d\in\bm{\mathcal{D}}} \alpha_d=\sum_{d\in\bm{\mathcal{D}}} |\alpha_d|=\|\bm{\alpha}\|_1$.
The linear term can thus be interpreted as a weighted 
$\ell_1$-norm penalty, with weights given by 
$c_d\sqrt{P_d^2+Q_d^2}$, which promotes sparsity in 
$\bm{\alpha}$.


Notably,  some existing DR optimization methods already embed this $\ell_1$-equivalent
structure implicitly through curtailment-minimization objectives of the form  $\min_{\bm{\alpha}} \sum_d\alpha_dP_d$, which may incidentally yield weakly sparse solutions. 
However, in such formulations, sparsity 
emerges as a by-product of minimizing total curtailment rather 
than as an explicitly controlled optimization target. In contrast, this paper develops a DR optimization formulation 
that explicitly incorporates sparsity as a design objective. 
To achieve highly sparse load reduction decisions within this 
new formulation, we leverage the sparsity-enforcement heuristics 
developed in our previous work~\cite{SparseFeas} to adaptively 
adjust the sparsity coefficients $c_d$.





The resulting nonlinear program is solved using a circuit-based interior-point solver \cite{sugar-pf-Amrit}. To handle the non-differentiability of the piecewise-linear droop characteristics in Fig.~\ref{fig: droop response}, quadratic smoothing is applied near the breakpoints, following our previous work \cite{SparseFeas-Freq}.

Meanwhile, achieving highly sparse solutions in large systems without numerical difficulties requires proper initialization. We first solve a dense optimization (\textit{Problem~\ref{prob: sparse load reduction}} without the linear term in the objective function) for a strictly feasible starting point and then solve a sequence of subproblems that progressively increase the sparsity level by updating the coefficients $\bm{c}=[c_d]_{d\in\bm{\mathcal{D}}}$. Each subproblem is warm-started from the previous solution and converges within only a few iterations. At each update step, we apply the sparsity-enforcing mechanism from our prior work \cite{SparseFeas}. The bus-wise weight $c_d$ is adaptively toggled between a larger value $c_H=10$ and a smaller value $c_L=0.1$ for each candidate load $d$, introducing adaptively uneven penalties across locations and promoting highly sparse yet numerically stable solutions, with the choice of $c_H$ and $c_L$ theoretically justified in \cite{SparseFeas}. Algorithm~\ref{alg:sparse-load-reduction} illustrates these steps.

\begin{algorithm}
\LinesNotNumbered
\caption{Sparse Load Reduction Algorithm}
\label{alg:sparse-load-reduction}
\KwIn{ casedata, candidate flexible loads $\bm{\mathcal{D}}$}
\KwOut{sparse load reduction decisions \bm{$\alpha^\star$}}

    {\bf Initialize parameters:  } sparsity shrinkage $r \gets  0.95$, weights $c_L \gets 0.1, c_H\gets 10$;  threshold $\epsilon \gets 10^{-6} $

	{\bf Initialize solution} 
    $\bm{x=[v,\alpha, \Delta P, \Delta f, Q]}$ by Dense Problem (Problem \ref{prob: sparse load reduction} without sparse objective term)\\
    {\bf Initialize sparsity coefficients: } $c_d\gets c_{\text{H}}$ for $\forall\,d \in \bm{\mathcal{D}}$

\Repeat{fail to converge to sparser solution}{
1. Update $\bm{\alpha}$ (along with $\bm{x}$) by Sparse Problem \ref{prob: sparse load reduction} using the updated $\bm{c}$ 

2. Get selected location set $\bm{\mathcal{S}}$ and num. of locations
\[\bm{\mathcal{S}}\gets \{ d
~|~ \alpha_d \cdot \sqrt{P_d^2+Q_d^2} \geq \epsilon \}\]
\[K_{\text{sparse}}\gets |\bm{\mathcal{S}}| \text{\footnotesize ~~~ (set cardinality)}\] 

3. \textbf{Update $\bm{c}$ from  $\bm{\alpha}$ to set a sparser goal}:

\indent (a) Update $K_{\textbf{sparse}}\gets \text{round}(r\cdot K_{\textbf{sparse}})$

\indent (b) Update $c_d \text{ for } \forall\,d \in \bm{\mathcal{D}}$:
         \begin{align}
             c_d\gets c_{\text{L}},& \text{if } d\in TopK_{\text{sparse}} (\alpha_d\cdot \sqrt{P_d^2+Q_d^2})\notag \\
             & \text{\footnotesize ~~~ i.e., top K largest curtailment locations}\notag\\
             c_d\gets c_{\text{H}},& else\notag
         \end{align}

}

\end{algorithm}

\section{Results}
\label{sec:Results}

\noindent This section presents the experiments conducted to evaluate the efficacy of our proposed method from the following dimensions.
\begin{figure*}[t]
  \centering


  \begin{subfigure}[b]{0.32\linewidth}
    \centering
    \includegraphics[width=\linewidth]{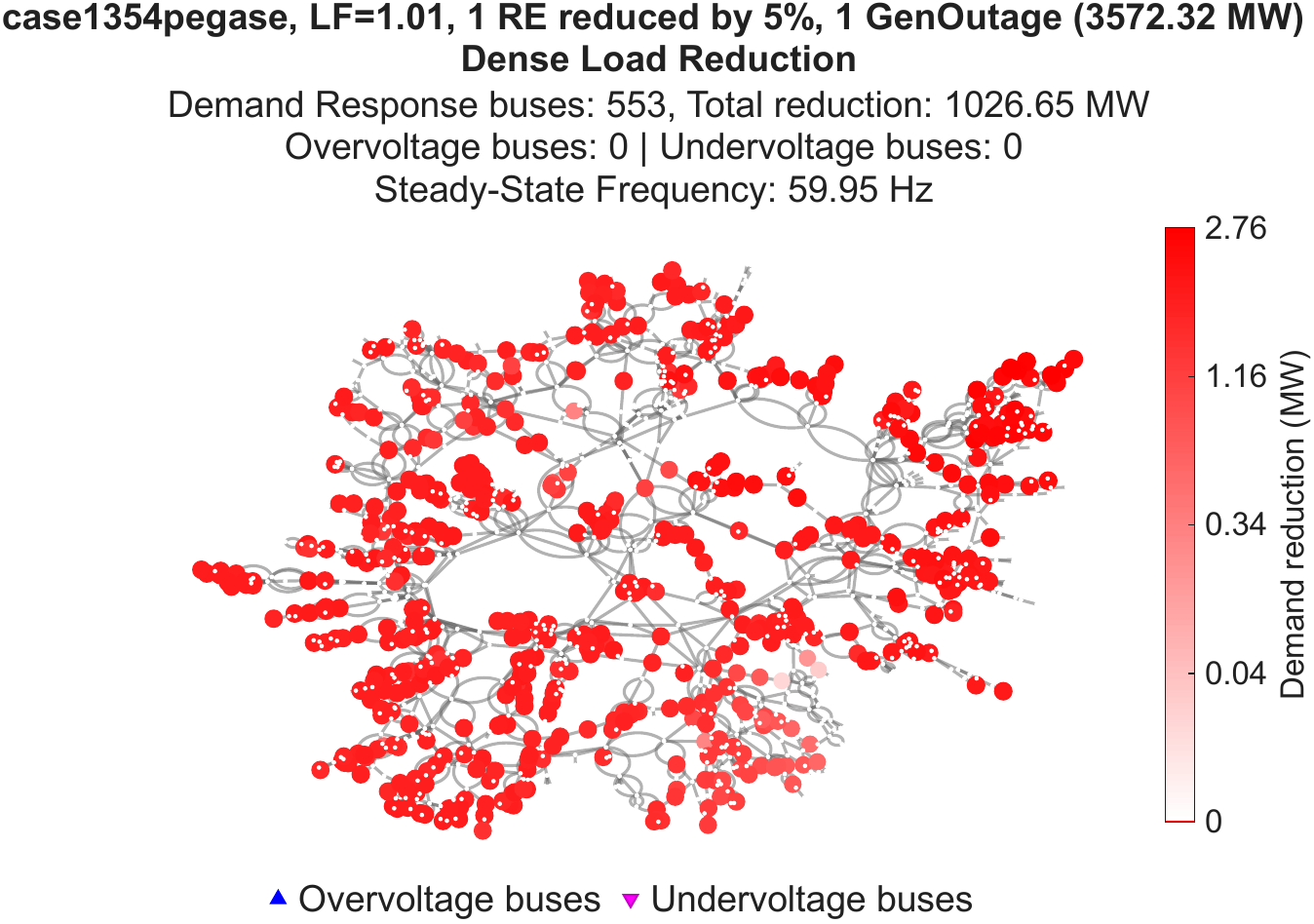}
    \caption{Dense.}\label{fig:case1354-dense-gen}
  \end{subfigure}
  \hfill
  \begin{subfigure}[b]{0.32\linewidth}
    \centering
    \includegraphics[width=\linewidth]{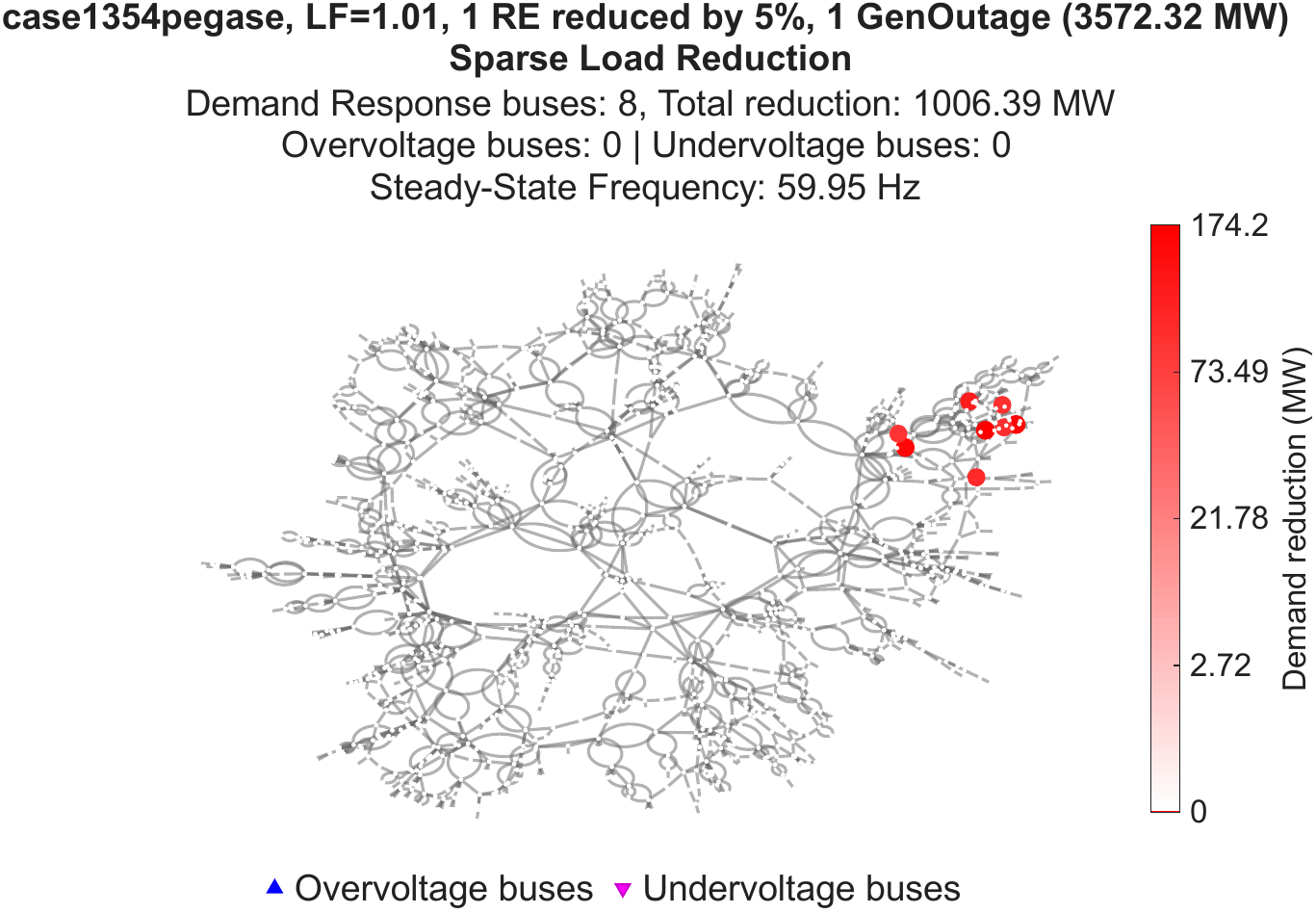}
    \caption{Sparse.}\label{fig:case1354-sparse-gen}
  \end{subfigure}
  \hfill
  \begin{subfigure}[b]{0.32\linewidth}
    \centering
    \includegraphics[width=\linewidth]{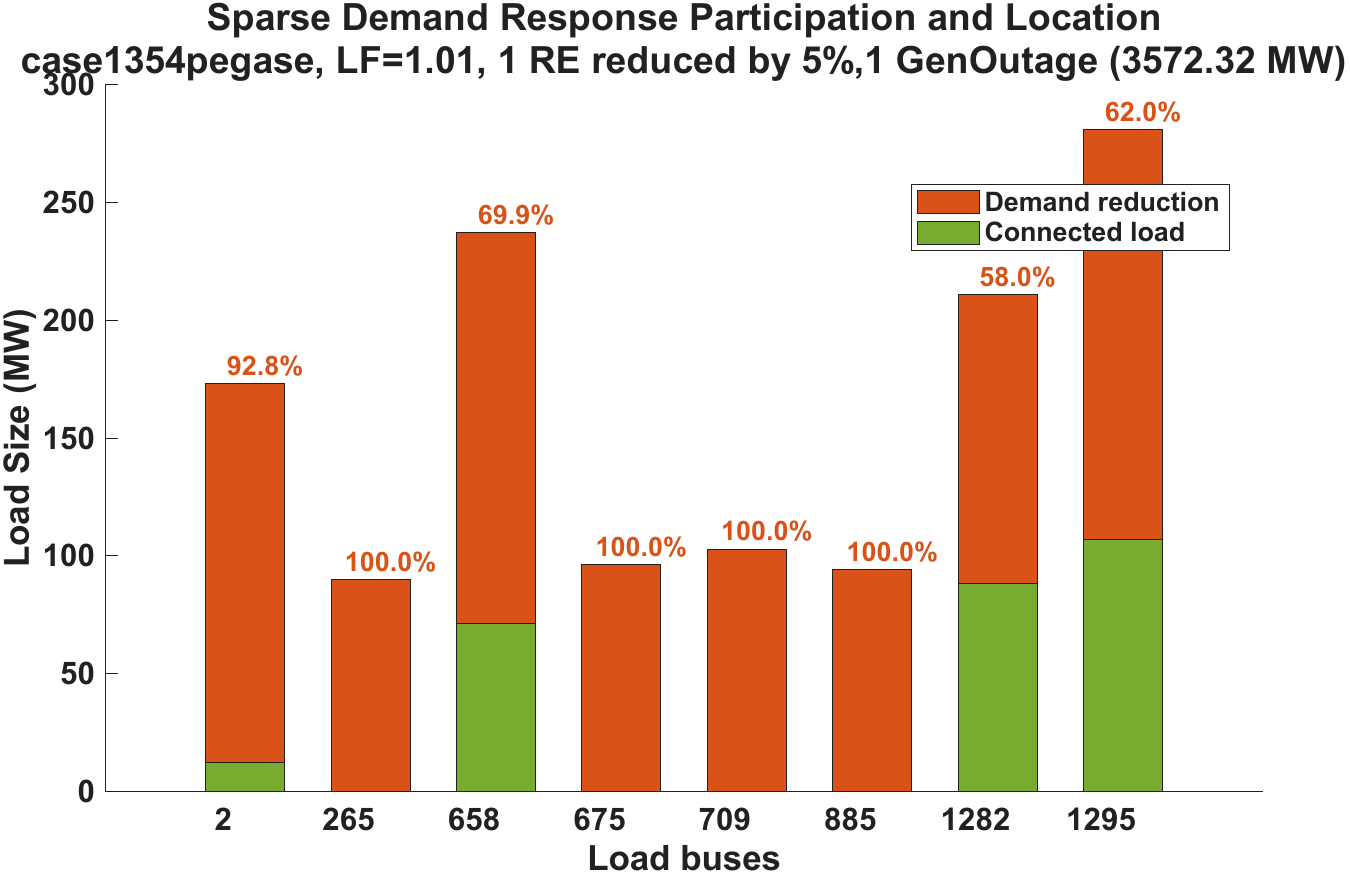}
    \caption{Percentage of  curtailment at 8 selected buses.}\label{fig:case1354-bar-gen}
  \end{subfigure}

  \caption{Targeted provisioning of demand-side operating reserves under an N-1 generator outage. The sparse formulation identifies 8 locations requiring a total reserve capacity of 1006.39 MW, compared with 553 locations and 1026.65 MW identified by the dense formulation.}
  \label{fig:sparse-load-reduction-genoutage}
\end{figure*}
\begin{figure*}[t]
  \begin{subfigure}[b]{0.32\linewidth}
    \centering
    \includegraphics[width=\linewidth]{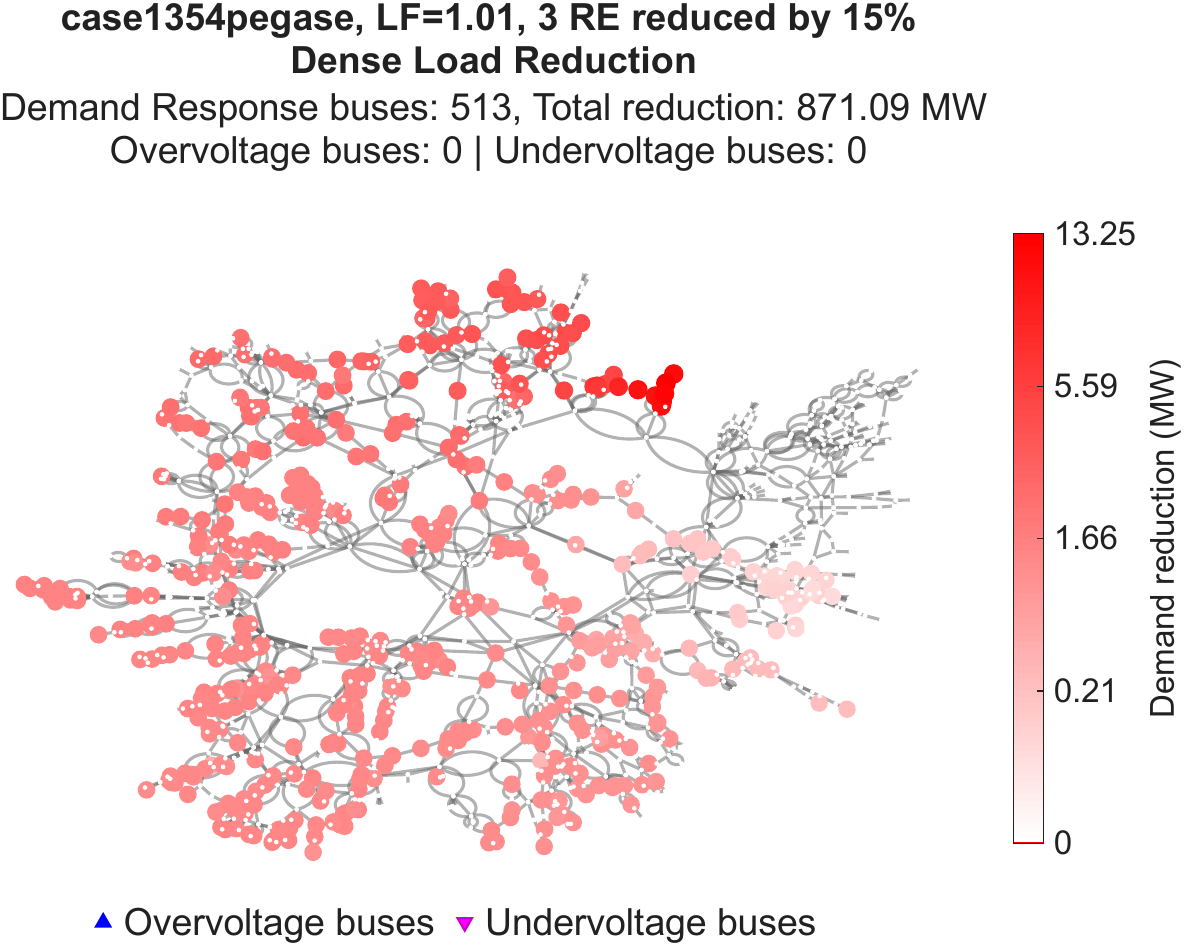}
    \caption{Dense.}\label{fig:case1354-dense-hd}
  \end{subfigure}
  \hfill
  \begin{subfigure}[b]{0.32\linewidth}
    \centering
    \includegraphics[width=\linewidth]{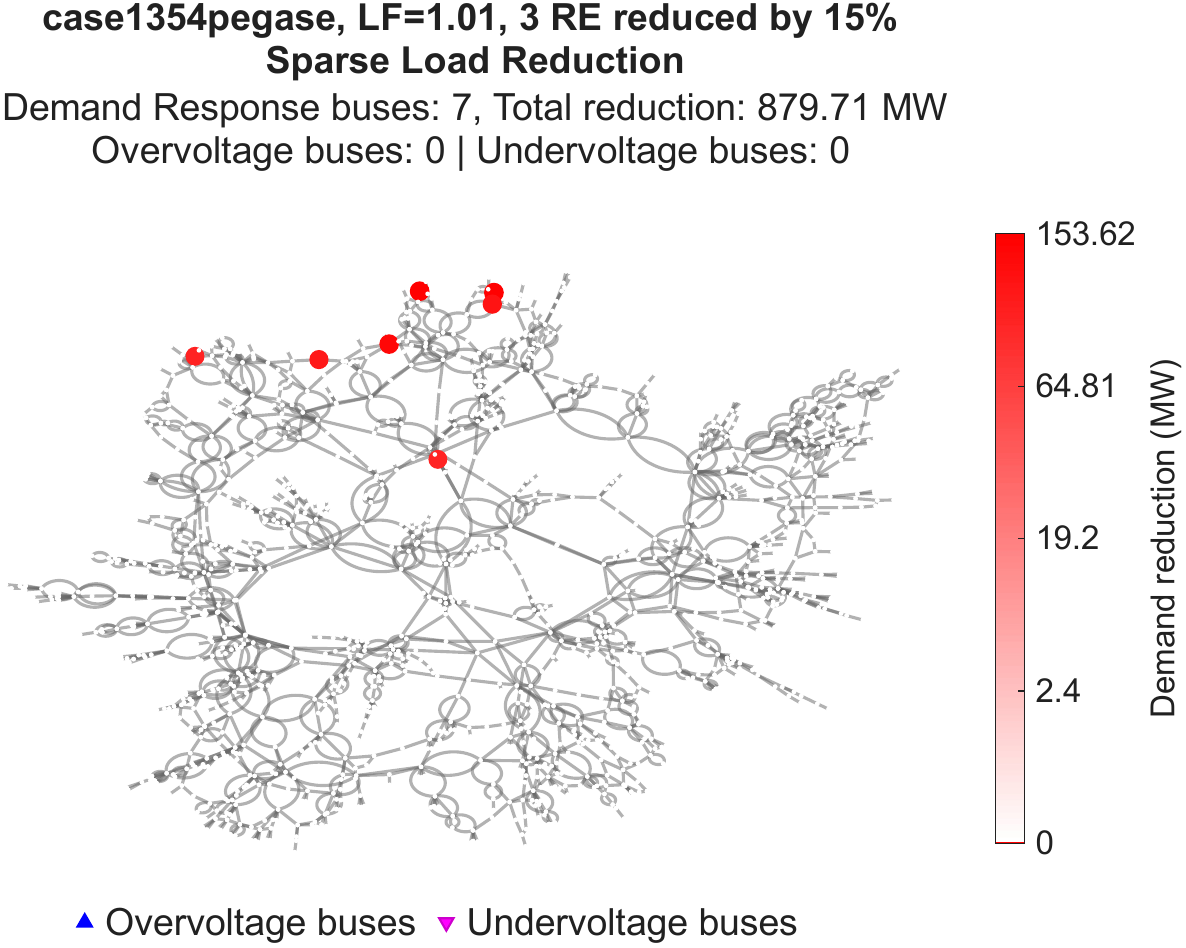}
    \caption{Sparse.}\label{fig:case1354-sparse-hd}
  \end{subfigure}
  \hfill
  \begin{subfigure}[b]{0.32\linewidth}
    \centering
    \includegraphics[width=\linewidth]{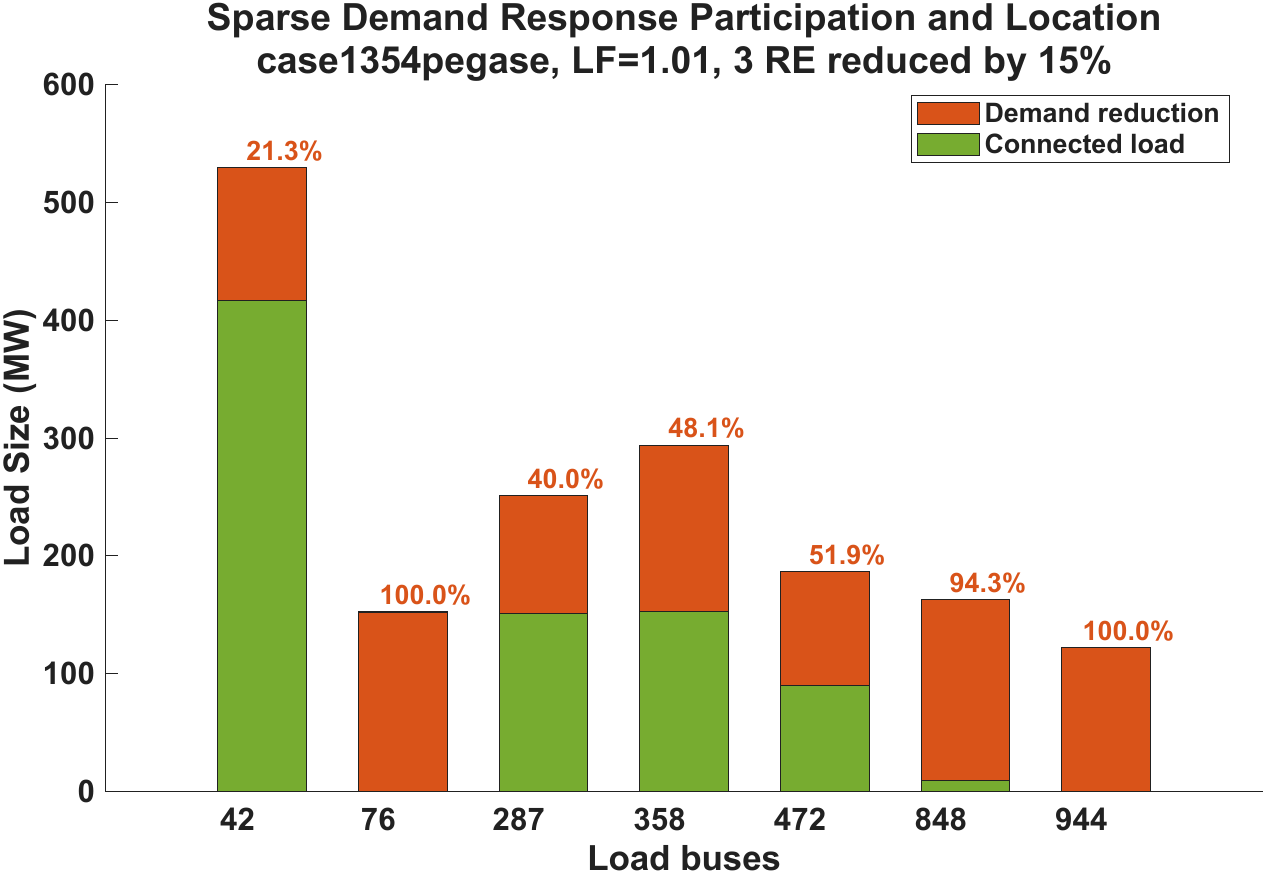}
    \caption{Percentage of curtailment at 7 selected buses.}\label{fig:case1354-bar-hd}
  \end{subfigure}

  \caption{Provisioning load-curtailment capacity under high-demand conditions. The sparse formulation identifies 7 locations requiring a total curtailment capacity of 879.71 MW, compared with 513 locations and 871.09 MW identified by the dense formulation.}
  \label{fig:sparse-load-reduction-high-demand}
  \vspace{-4mm}
\end{figure*}

\begin{enumerate}[leftmargin=3.6mm]
  \item \textbf{Sparse recovery under capacity-driven reliability risks:} 
  We first investigate sparse load reduction in addressing capacity-driven reliability risks by answering the  question:
\textit{Can a small set of strategically located demand-side resources provide sufficient corrective support to maintain grid reliability under representative adverse operating conditions?}
To this end, Section~\ref{sec: risk mitigation} examines two representative types of reliability risks: N-1 generator outages and high-demand conditions, with realistic assumptions of intermittent generation shortfalls. 
  \item \textbf{Sparse vs. dense comparison:} We next examine the implications of explicitly promoting 
  sparsity in load reduction decisions. Two key questions arise: 
  \textit{How do sparse load reduction decisions compare with 
  their dense counterparts? Does promoting sparsity compromise 
  curtailment efficiency (i.e., increase the total amount of 
   curtailment)?} Section~\ref{sec:densevssparse} addresses these questions through a comparative study.
  \item \textbf{Sparsity-induced trade-offs in load reductions:} The ability to achieve sparse load reduction decisions 
  depends on the flexibility available at individual loads. 
  This motivates the following question: 
  \textit{How does the maximum curtailment capacity 
  $\alpha_d^\text{max}$ affect the sparsity of load reduction 
  decisions?} Section~\ref{sec:enrollment} characterizes this trade-off across different curtailment capacity levels.

  \item \textbf{Speed and scalability:} Beyond the quality of the load reduction decisions, the 
  practical applicability of the proposed algorithm depends 
  on its computational efficiency. Accordingly, we investigate 
  the following questions: \textit{How well does the proposed 
  algorithm scale with increasing system size? Is it 
  computationally viable for large-scale power systems?}
  Section~\ref{section: scalability} addresses these questions by evaluating the algorithm's runtime across systems of different sizes.
\end{enumerate}

We test and compare two methods: 
\begin{enumerate}
    \item \textbf{(Proposed) Sparse Load Reduction} which solves \textit{Problem~\ref{prob: sparse load reduction}} in Section \ref{subsec: sparse load reduction}, and

    \item  \textbf{(Baseline) Dense Load Reduction } which solves \textit{Problem~\ref{prob: sparse load reduction}} without considering the  sparsity promoting linear term in the objective function, i.e., it is the dense optimization used for initializing the sparse problem.
\end{enumerate}


We conduct experiments on five modified transmission test systems (\texttt{case30}, \texttt{case118}, \texttt{case\_ACTIVSg200},  \texttt{SouthCarolina500} and \texttt{case1354pegase}), each  with an assumed varying penetration of weather-dependent resources. 

\subsection{Sparse Recovery under Capacity-Driven Reliability Risks.}
\label{sec: risk mitigation}

We construct two sets of experiments to validate our proposed method's effectiveness in risk mitigation:

\begin{table*}[h]
\caption{Sparse vs. dense method comparison in terms of sparsity level. }
\label{tab: sparsity comparison}
\setlength{\tabcolsep}{5pt}
\footnotesize
\begin{tabular}{llccccc}
\toprule
\textbf{System} & \textbf{Setting} & \textbf{Num. Tested Cases} & \textbf{Num. Candidates } & \multicolumn{2}{c}{\textbf{Num. of selected locations}} & \textbf{Sparsity Improvement } \\
\cmidrule(lr){5-6}
                &                  &                    & $|\bm{\mathcal{D}}|$          & $|\bm{\mathcal{S^*}}|_{\mathrm{dense}}$ & $|\bm{\mathcal{S^*}}|_{\mathrm{sparse} }$(Proposed) &\textbf{Ratio (SIR)}  \\
\midrule
30-bus           & High Demand &  195 &  20 &  20 [20--20]   &    2 [1--7]   & 10x \\
                 & N-1 Contingency  &  870 &  20 &  20 [7--20]    &    3 [1--18]  & 6.67x \\
\midrule
118-bus          & High Demand &   50 &  90 &  90 [90--90]   &    1 [1--12]  & 90x \\
                 & N-1 Contingency  &  498 &  90 &  48 [15--87]   &    4 [1--43]  & 12x \\
\midrule
case\_ACTIVSg200       & High Demand &   60 & 108 & 108 [108--108] &  4.5 [1--17]  & 24x \\
                 & N-1 Contingency  &  322 & 108 & 108 [31--108]  &    4 [1--78]  & 27x \\
\midrule
SouthCarolina500 & High Demand &  441 & 200 & 200 [152--200] &    5 [1--73]  & 40x\\
                 & N-1 Contingency  &  600 & 200 & 200 [193--200] &    6 [1--104] & 33.3x \\
\midrule
case1354pegase   & High Demand &  209 & 566 & 531 [446--558] &   26 [1--301] & 20x \\
                 & N-1 Contingency  &  190 & 566 & 448 [306--565] & 18.5 [1--130] & 24x \\
\bottomrule
\end{tabular}
\footnotesize
 
Num. of selected locations is reported by median [min--max]\\
{Metric  $SIR = \frac{|\bm{\mathcal{S^*}}|_\text{dense}}{|\bm{\mathcal{S^*}}|_\text{sparse}}$  quantifies how much the proposed method outperforms the baseline in terms of sparsity level.}\\

\end{table*}

\textbf{Experiment 1 (N-1 contingency):} In this experiment, reliability risks are directly induced by equipment failure on stressed systems. We create stressed system conditions by slightly increasing the load by $1\%$, and reducing the outputs of $N_{RE}$ intermittent generation 
resources to represent severe weather events.  The system 
remains secure under pre-contingency conditions but fails 
to maintain reliability and/or frequency security following 
a generator outage. Based on the generators' real power 
outputs, we select the top-10 most severe N-1 generator contingencies for study. For systems with fewer than 10 generators, all N-1 generator outages are evaluated. In this experiment, the frequency-aware modeling ~\eqref{eqn:droop response}-\eqref{eqn:freq boound} is  integrated within \emph{Problem~\ref{prob: sparse load reduction}}, with frequency bounds being $\pm 0.3~Hz$ in all cases.  
The solution will therefore inform the planning of demand-side operating reserves (e.g., 10-minute or 30-minute reserves) by identifying where and how much load reduction should be prepared in advance to return the system to a safe operating equilibrium after a contingency.

\textbf{Experiment 2 (high demand):} In this experiment, capacity driven reliability risks are induced by high-demand low-generation conditions. We
increase load demand to represent high day-ahead load forecasts and, at the same time, substantially reduce intermittent
generation outputs to represent severe weather events. For this experiment, a variant of \textit{Problem \ref{prob: sparse load reduction}} that removes frequency-aware modeling ~\eqref{eqn:droop response}-(\ref{eqn:freq boound}) is used, analyzing the system behavior at nominal frequency.
The solution will therefore inform flexible load enrollment requirement, i.e., which   and how much load should enroll  to maintain reliability under the forecasted conditions.

For both experiment settings, voltage-magnitude limits are taken from the case data; for instance, in \texttt{case30}, the limits are $0.95 \leq |V| \leq 1.10$~p.u. at generator buses and $0.95 \leq |V| \leq 1.05$~p.u. elsewhere;  and all load buses are
treated as potential candidates for DR participation. Section~\ref{sec:enrollment} varies the maximum curtailment capacity explicitly. 

Notably, the above experiment designs are to create realistic test scenarios. The proposed formulation itself is agnostic to the number of
candidate buses, the per-bus load reduction features, and other system configurations, all of which can be re-set
from enrollment data and operating conditions in practice.

\subsubsection{Provisioning Demand-Side Operating Reserve for N-1 Frequency Security}
\label{sec:n1-Security}
 
In Experiment 1, we investigate how sparse load reduction can 
inform demand-side operating-reserve procurement by identifying 
where and how much reserve capacity should be made available 
in advance to ensure post-contingency security. 
Fig.~\ref{fig:sparse-load-reduction-genoutage} illustrates the 
effectiveness of the proposed sparse formulation in this 
context, using \texttt{case1354pegase} 
as a representative test system. In Figs.~\ref{fig:case1354-dense-gen}--\ref{fig:case1354-bar-gen}, a stressed system is created by a 1\% increase in demand with $N_{RE}=1$
intermittent source reducing 5\% output. 
Following a 3572.32~MW generator outage, the sparse formulation requires 1006.39~MW at
only 8 buses, which is 70x more targeted than the dense baseline whose decision suggests
1026.65~MW reserve across 553 buses.

\subsubsection{Provisioning Curtailment under High-Demand Stress}
\label{sec:highdemand} 
In Experiment~2, we investigate how sparse load reduction can 
inform flexible load requirement under anticipated 
high-demand conditions. Fig.~\ref{fig:sparse-load-reduction-high-demand} 
illustrates the load reductions recommended by the dense and 
sparse formulations. Consistent with the findings of Experiment~1, 
the sparse formulation achieves comparable total load reductions 
while involving substantially fewer participating load locations.

\vspace{-2mm}

\subsection{Sparse vs. Dense Comparison}
\label{sec:densevssparse}
\begin{figure}
  \centering
  
  \begin{subfigure}[b]{0.42\linewidth}
    \centering
    \includegraphics[width=1.0\linewidth]{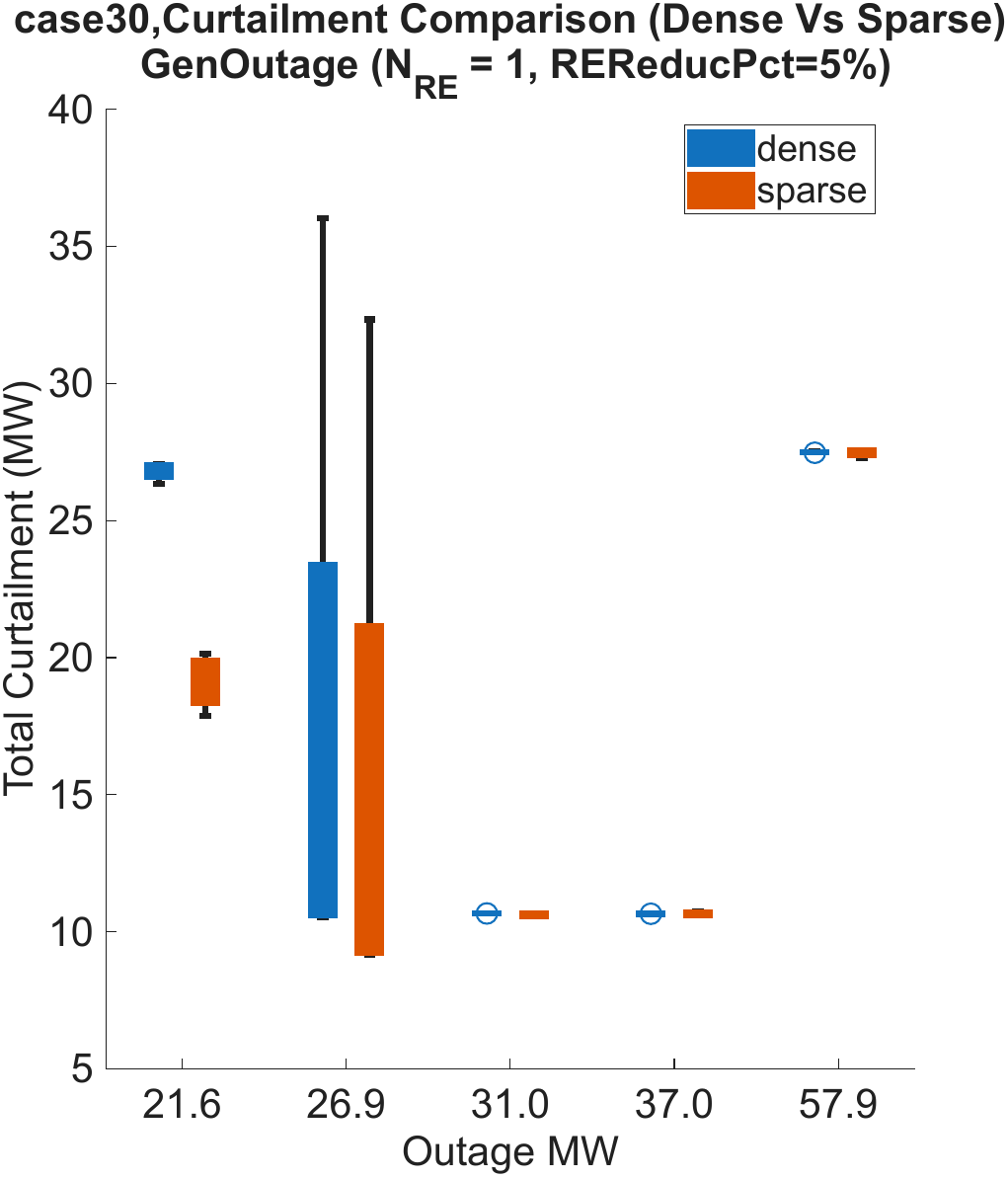}
    \caption{}\label{fig:case30-GO-MW-Comp}
  \end{subfigure}
  \hfill
  \begin{subfigure}[b]{0.48\linewidth}
    \centering
    \includegraphics[width=1\linewidth]{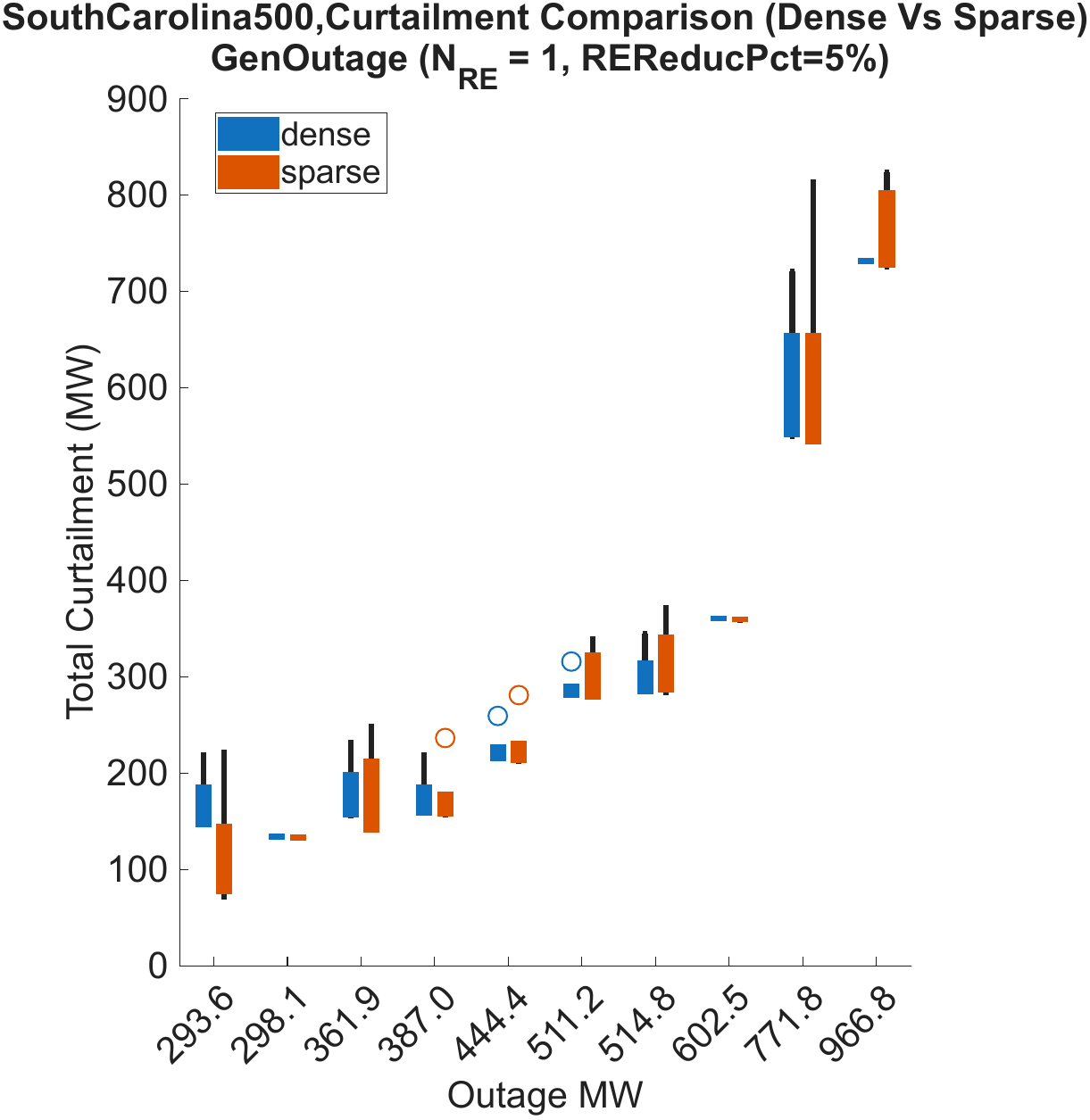}
    \caption{}\label{fig:case500-GO-MW-Comp}
  \end{subfigure}
  \caption{Sparse vs. Dense DR comparison in terms of curtailing efficiency. The total amount of real power (MW) curtailed by dense and sparse formulations track closely at every stress level, indicating that sparsity can be well achieved without increasing the overall curtailment requirement, i.e., sparse load reduction does not sacrifice curtailment efficiency.
  }
  \label{fig: MW Comp}
  
\end{figure}

Fig.~\ref{fig:sparse-load-reduction-genoutage} and Fig.~\ref{fig:sparse-load-reduction-high-demand} already compared the dense and sparse load reduction results on 2 distinct test scenarios. In this section, we verify the findings through a comprehensive comparison study across a set of over 3,000 test scenarios spanning different sized systems. The experiments cover settings across varying load factors from 1.01
to 1.05, varying number of  weather-dependent generation sources from $N_{RE}=1$ to $N_{RE}=10$, each experiencing 5\% to 45\% reduced output, and capacity level $\alpha^{\max}$ ranging from 20\% to 100\%. 

Table \ref{tab: sparsity comparison} compares the two methods across 3435 test scenarios in terms of sparsity level, showing that our sparse method, on average, achieves 6x-90x sparser decisions than the dense counterpart. Fig. \ref{fig: MW Comp} further demonstrates that such improved sparsity is obtained without sacrificing curtailment efficiency, by showing comparable total MW curtailed from the sparse and dense strategies.

\begin{figure}[!t]
  \centering
  \begin{subfigure}[b]{0.49\linewidth}
    \centering
    \includegraphics[width=\linewidth]{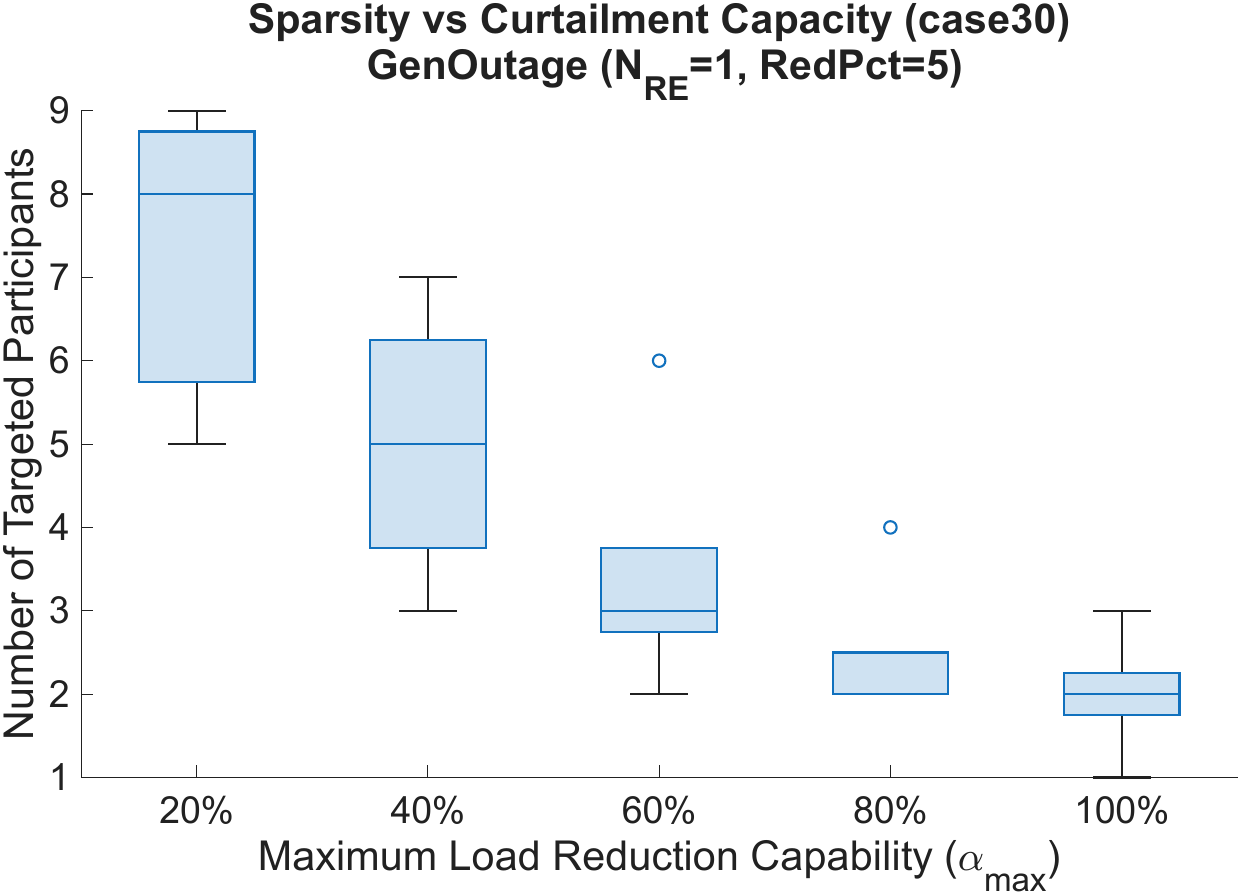}
    \caption{}\label{fig:30-GO-SparseVSCurtailment}
  \end{subfigure}
  \hfill
  \begin{subfigure}[b]{0.49\linewidth}
    \centering
    \includegraphics[width=\linewidth]{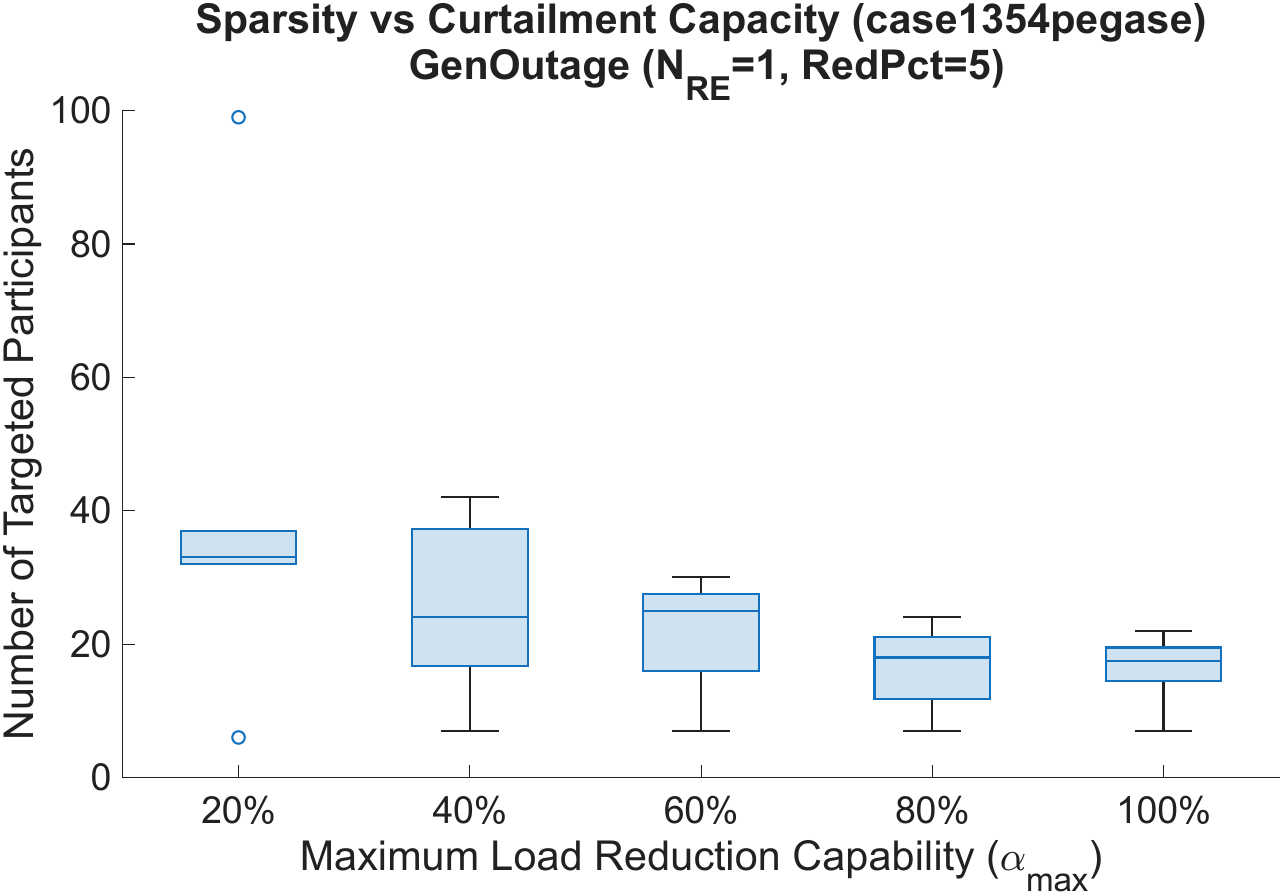}
    \caption{}\label{fig: 1354-GO-SparseVSCurtailement}
  \end{subfigure}


  \caption{The curtailment capacity-sparsity trade-off reveals a convex decreasing trend, where modest increases in ($\alpha^{\max}$) at lower capacity levels can result in substantial sparsity improvements, whereas the  marginal benefits diminish at higher capacity levels. This suggests that high DR enrollment capacity is not a prerequisite for achieving strongly sparse participation; and that even relatively limited existing flexibility enrolled can readily enable highly targeted DR decisions without requiring substantial capacity expansion.}
  \label{fig: sparsityVSCurtailibity}
\end{figure}

\subsection{Sparsity-Induced Trade-offs in Load Reductions}
\label{sec:enrollment}

This section studies the impact of $\alpha^{\max}$ on load reduction decisions. 
We vary $\alpha^{\max}$ uniformly across all candidate buses from 20\% to 100\%
and solve \emph{Problem~\ref{prob: sparse load reduction}}. 
Fig.~\ref{fig: sparsityVSCurtailibity} illustrates the distribution of the number of participating load locations 
across different curtailment capacity levels for two 
representative test systems. 
Across the experimental settings, 
increasing the maximum curtailment capacity generally reduces 
the number of participating load locations, thereby enabling 
sparser load reduction decisions. Notably, the reduction in 
the number of participating locations is more pronounced at 
lower curtailment capacity levels, with diminishing gains 
as $\alpha^{\max}$ increases. These observations suggest that, when planning DR enrollment, even modest increases in the curtailment capacity committed by individual loads can substantially reduce the number of loads that need to be enrolled, particularly when their initial curtailment capacities are low.

\subsection{Speed and Scalability}
\label{section: scalability}
\begin{figure}[!t]
    \centering
    \includegraphics[width=0.8\linewidth]{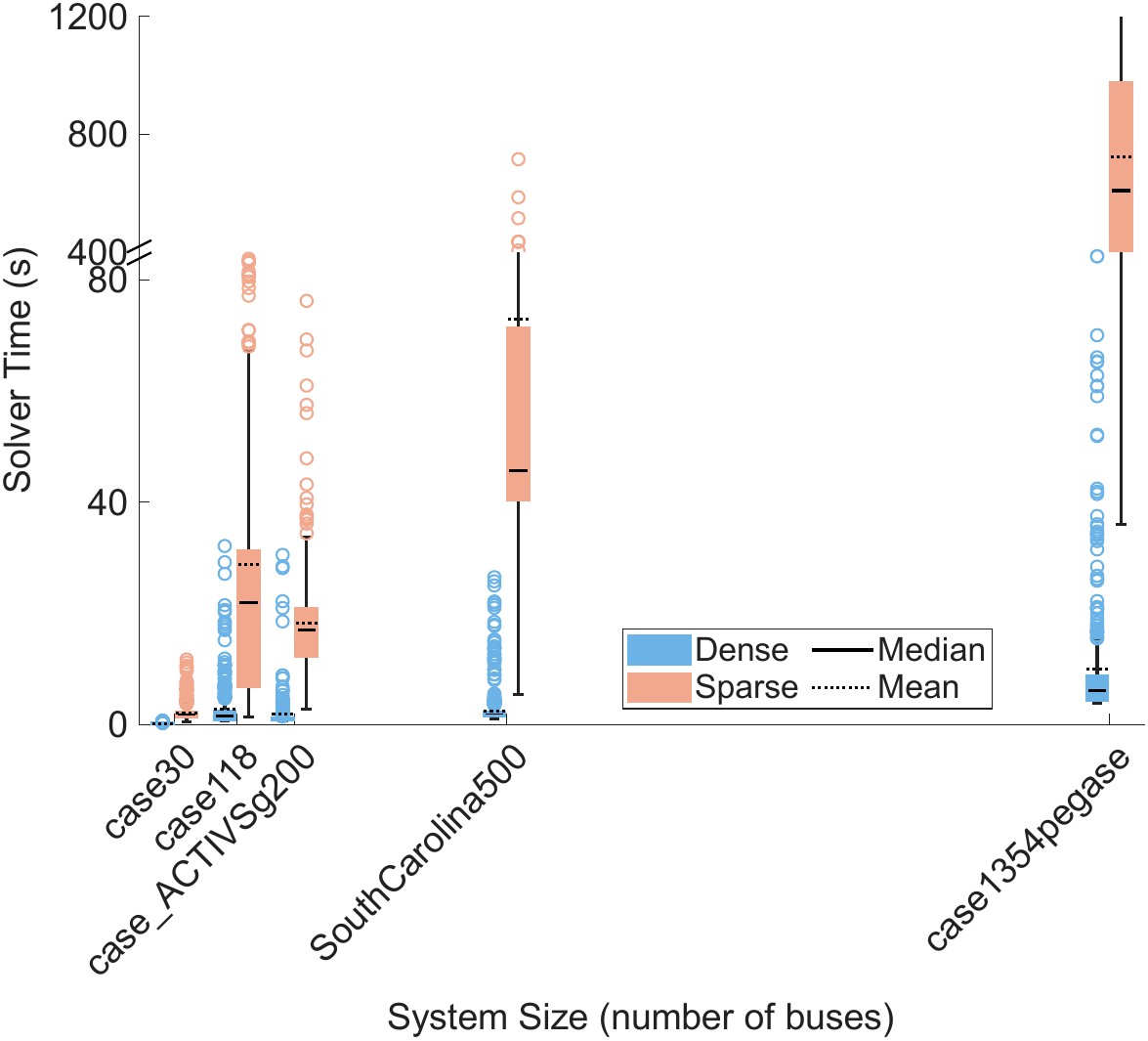}
    \caption{
    Runtime and scalability on different sized systems for the dense and proposed method (Sparse runtimes include the initial dense solve). Quantile-based box plots are used.}  
    \label{fig: scalability}
\end{figure}

 Fig.~\ref{fig: scalability} evaluates the execution time across systems of different sizes, ranging from 30-bus to 1354-bus networks. On average, a solution takes 2.1~s on the 30-bus system, 18--29~s on the 118- and 200-bus systems, 73~s on the 500-bus system, and about 12~min (723~s) on the 1354-bus system. The corresponding runtimes for the dense baseline method are 0.19~s, 2.70~s, 1.85~s, 2.42~s, and 10.03~s, respectively. 

\section{Conclusion and Future Work}
\label{sec:Conclusion}

This paper presented a sparse optimization framework for targeted DR enrollment and demand-side operating reserve preparation under capacity-driven reliability risks, accounting for AC feasibility and, when needed, post-contingency steady-state frequency security.
Experiments across 3,435 scenarios on five test systems ranging from 30 to 1,354 buses demonstrate that the proposed method reduces the number of required resource locations by a factor of 6--90 while achieving comparable total curtailment to non-sparsity-promoting formulations.
The results further reveal that modest increases in per-load curtailment capability at lower capacity levels can substantially reduce the number of locations requiring flexibility provisioning.


\bibliographystyle{IEEEtran}
\bibliography{main}

\begin{thebibliography}{10}
\providecommand{\url}[1]{#1}
\csname url@samestyle\endcsname
\providecommand{\newblock}{\relax}
\providecommand{\bibinfo}[2]{#2}
\providecommand{\BIBentrySTDinterwordspacing}{\spaceskip=0pt\relax}
\providecommand{\BIBentryALTinterwordstretchfactor}{4}
\providecommand{\BIBentryALTinterwordspacing}{\spaceskip=\fontdimen2\font plus
\BIBentryALTinterwordstretchfactor\fontdimen3\font minus \fontdimen4\font\relax}
\providecommand{\BIBforeignlanguage}[2]{{%
\expandafter\ifx\csname l@#1\endcsname\relax
\typeout{** WARNING: IEEEtran.bst: No hyphenation pattern has been}%
\typeout{** loaded for the language `#1'. Using the pattern for}%
\typeout{** the default language instead.}%
\else
\language=\csname l@#1\endcsname
\fi
#2}}
\providecommand{\BIBdecl}{\relax}
\BIBdecl

\bibitem{nerc_ltra25}
\BIBentryALTinterwordspacing
{North American Electric Reliability Corporation}, ``2025 long-term reliability assessment,'' Tech. Rep., Jan. 2026. [Online]. Available: \url{https://www.nerc.com/globalassets/our-work/assessments/nerc_ltra_2025.pdf}
\BIBentrySTDinterwordspacing

\bibitem{inertia2016}
P.~Tielens and D.~Van~Hertem, ``The relevance of inertia in power systems,'' \emph{Renewable and sustainable energy reviews}, vol.~55, pp. 999--1009, 2016.

\bibitem{ChileBlackout-2025}
\BIBentryALTinterwordspacing
{Electric Power Research Institute}, ``{EPRI} review of {CEN} blackout investigation,'' Electric Power Research Institute, Tech. Rep., Aug. 2025, independent review of EAF 089/2025, published by the Coordinador El\'ectrico Nacional. [Online]. Available: \url{https://www.coordinador.cl/wp-content/uploads/2025/08/EPRI-Review-CEN-blackout-investigation.pdf}
\BIBentrySTDinterwordspacing

\bibitem{NYSDPS2025Reliability}
\BIBentryALTinterwordspacing
{New York State Department of Public Service}, ``2025 electric reliability performance report,'' Office of Resilience, Utility Security, Nuclear Affairs and Emergency Preparedness, Albany, NY, Tech. Rep. Case 26-E-0017, Jun. 2026. [Online]. Available: \url{https://documents.dps.ny.gov/public/Common/ViewDoc.aspx?DocRefId=\%7BB075B79E-0000-C714-AEA1-87D66AB0FA00\%7D\&DocTitle=2025+Electric+Reliability+Performance+Report}
\BIBentrySTDinterwordspacing

\bibitem{grid-security-Vyas}
B.~Singer, A.~Pandey, S.~Li, L.~Bauer, C.~Miller, L.~Pileggi, and V.~Sekar, ``Shedding light on inconsistencies in grid cybersecurity: Disconnects and recommendations,'' in \emph{IEEE Symposium on Security and Privacy (SP)}.\hskip 1em plus 0.5em minus 0.4em\relax IEEE Computer Society, 2022, pp. 554--571.

\bibitem{nyiso2024demandresponse}
\BIBentryALTinterwordspacing
{New York Independent System Operator, Inc.}, ``{NYISO} 2024 annual report on demand response programs,'' Tech. Rep., Feb. 2025. [Online]. Available: \url{https://www.nyiso.com/documents/20142/49931415/NYISO-2024-Annual-Report-on-Demand-Response-Programs.pdf/d0a21acb-eda1-09b6-a7c0-62e627f0b01d}
\BIBentrySTDinterwordspacing

\bibitem{nyiso_scr_2022}
\BIBentryALTinterwordspacing
M.~Srinivasan~Kumar and A.~Hormovitis, ``Special case resources ({SCR}): Demand response in-depth,'' New York Independent System Operator ({NYISO}), Rensselaer, NY, Training Document, May 2022. [Online]. Available: \url{https://www.nyiso.com/documents/20142/30712914/Demand-Response-Special-Case-Resources.pdf}
\BIBentrySTDinterwordspacing

\bibitem{longfei2025_ercot}
L.~Wei, X.~Xu, C.-N. Yu, and S.~Moorty, ``Ercot electricity market: Evolution of ancillary services and new reserve modelling,'' in \emph{2025 IEEE Power \& Energy Society General Meeting (PESGM)}, 2025, pp. 1--5.

\bibitem{senbiswas2026_em}
R.~Sen~Biswas, X.~Guo, and J.~Wan, ``{AI} for grid operations and electricity markets--accelerating interconnection studies, enhancing market clearing engine, and uncertainty aware decision support,'' in \emph{Increasing Market and Planning Efficiency through Improved Software Technical Conference}.\hskip 1em plus 0.5em minus 0.4em\relax FERC, Jul. 2026.

\bibitem{operatingreserve-back-nyiso}
\BIBentryALTinterwordspacing
P.~Jain, ``Operating reserve background,'' Presentation, Market Issues Working Group (MIWG), New York Independent System Operator, Rensselaer, NY, USA, Jan. 2019. [Online]. Available: \url{https://www.nyiso.com/documents/20142/4615689/2\%201242019\%20MIWG\%20Reserve\%20Background.pdf}
\BIBentrySTDinterwordspacing

\bibitem{dynamicreserves-nyiso}
\BIBentryALTinterwordspacing
{New York Independent System Operator}, ``Dynamic reserves: Market design complete,'' Management Committee, Dec. 2024. [Online]. Available: \url{https://www.nyiso.com/documents/20142/48652880/2024-12-18%20Dynamic%20Reserves%20MC.pdf/3e34cb2d-7450-045f-f590-80ddd6157f53}
\BIBentrySTDinterwordspacing

\bibitem{loadcurtail-pso-gwo}
T.~Jain and K.~Verma, ``Optimal load curtailment to improve reliability of composite power system with n-1 contingency,'' in \emph{2021 IEEE 2nd International Conference on Smart Technologies for Power, Energy and Control (STPEC)}.\hskip 1em plus 0.5em minus 0.4em\relax IEEE, 2021, pp. 1--6.

\bibitem{loadsheddingrelaxation2008}
T.~S. Fernandes, J.~Lenzi, and M.~A. Mikilita, ``Load shedding strategies using optimal load flow with relaxation of restrictions,'' \emph{IEEE Transactions on Power Systems}, vol.~23, no.~2, pp. 712--718, 2008.

\bibitem{computationalcomparison}
M.~A. Mostafa, M.~E. El-Hawary, G.~A.~N. Mbamalu, M.~M. Mansour, K.~M. El-Nagar, and A.~M. El-Arabaty, ``A computational comparison of steady state load shedding approaches in electric power systems,'' \emph{IEEE Trans. Power Syst.}, vol.~12, no.~1, pp. 30--37, Feb. 1997.

\bibitem{loadsheddingblackout}
R.~Mageshvaran and T.~Jayabarathi, ``Steady state load shedding to mitigate blackout in power systems using an improved harmony search algorithm,'' \emph{Ain Shams Eng. J.}, vol.~6, no.~3, pp. 819--834, Sep. 2015.

\bibitem{LoadSheddung-DG}
D.~Xu and A.~A. Girgis, ``Optimal load shedding strategy in power systems with distributed generation,'' in \emph{Proc. IEEE Power Engineering Society Winter Meeting}, vol.~2, 2001, pp. 788--793.

\bibitem{DRMILP-I}
M.~Parvania and M.~Fotuhi-Firuzabad, ``Demand response scheduling by stochastic scuc,'' \emph{IEEE Transactions on smart grid}, vol.~1, no.~1, pp. 89--98, 2010.

\bibitem{DRMILP-II}
M.~Parvania, M.~Fotuhi-Firuzabad, and M.~Shahidehpour, ``Iso's optimal strategies for scheduling the hourly demand response in day-ahead markets,'' \emph{IEEE Transactions on Power Systems}, vol.~29, no.~6, pp. 2636--2645, 2014.

\bibitem{DRMILNP-I}
J.~Aghaei, M.~I. Alizadeh, A.~Abdollahi, and M.~Barani, ``Allocation of demand response resources: toward an effective contribution to power system voltage stability,'' \emph{IET Generation, Transmission \& Distribution}, vol.~10, no.~16, pp. 4169--4177, 2016.

\bibitem{DRMILNP-II}
W.~Shi, N.~Li, X.~Xie, C.-C. Chu, and R.~Gadh, ``Optimal residential demand response in distribution networks,'' \emph{IEEE Journal on Selected Areas in Communications}, vol.~32, no.~7, pp. 1441--1450, 2014.

\bibitem{SparseFeas}
S.~Li, A.~Pandey, A.~Agarwal, M.~Jereminov, and L.~Pileggi, ``A lasso-inspired approach for localizing power system infeasibility,'' in \emph{IEEE Power \& Energy Society General Meeting (PESGM)}.\hskip 1em plus 0.5em minus 0.4em\relax IEEE, 2020, pp. 1--5.

\bibitem{SparseFeas-Freq}
S.~Vhakta, D.~Osipov, R.~S. Biswas, A.~Pandey, S.~Hosseinalipour, and S.~Li, ``Frequency-aware sparse optimization for diagnosing grid instabilities and collapses,'' in \emph{2026 IEEE Power \& Energy Society General Meeting (PESGM)}, 2026, pp. 1--5.

\bibitem{SparseFeas-MP}
Q.~Ma, R.~S. Biswas, D.~Osipov, G.~Qu, S.~Kar, and S.~Li, ``Multi-period sparse optimization for proactive grid blackout diagnosis,'' \emph{Electric Power Systems Research}, vol. 262, p. 113540, 2027.

\bibitem{SparseFeas4DNet}
E.~Foster, A.~Pandey, and L.~Pileggi, ``Three-phase infeasibility analysis for distribution grid studies,'' \emph{Electric Power Systems Research}, vol. 212, p. 108486, 2022.

\bibitem{SparseFeas4TnDNet}
M.~H. Ali and A.~Pandey, ``Distributed primal-dual interior point framework for analyzing infeasible combined transmission and distribution grid networks,'' \emph{arXiv preprint arXiv:2409.14532}, 2024.

\bibitem{SparseFeas-voltage}
\BIBentryALTinterwordspacing
Q.~Ma, S.~Hosseinalipour, M.~Shi, J.~Drgona, and S.~Li, ``Voltage-regulated sparse optimization for proactive diagnosis of voltage collapses,'' 2025. [Online]. Available: \url{https://arxiv.org/abs/2511.06528}
\BIBentrySTDinterwordspacing

\bibitem{sparsePFref15-spice}
P.~W. Tuinenga, \emph{SPICE: a guide to circuit simulation and analysis using PSpice}.\hskip 1em plus 0.5em minus 0.4em\relax Prentice Hall, 1995, vol.~2.

\bibitem{sugar-pf}
M.~Jereminov, D.~M. Bromberg, A.~Pandey, M.~R. Wagner, and L.~Pileggi, ``Evaluating feasibility within power flow,'' \emph{IEEE Transactions on Smart Grid}, vol.~11, no.~4, pp. 3522--3534, 2020.

\bibitem{sugar-pf-Amrit}
A.~Pandey, M.~Jereminov, M.~R. Wagner, D.~M. Bromberg, G.~Hug, and L.~Pileggi, ``Robust power flow and three-phase power flow analyses,'' \emph{IEEE Transactions on Power Systems}, vol.~34, no.~1, pp. 616--626, 2018.

\bibitem{SUGAR-SE-Li}
S.~Li, A.~Pandey, S.~Kar, and L.~Pileggi, ``A circuit-theoretic approach to state estimation,'' in \emph{IEEE PES Innovative Smart Grid Technologies Europe (ISGT-Europe)}, 2020, pp. 1126--1130.

\bibitem{convexSE-LAV-Li}
S.~Li, A.~Pandey, and L.~Pileggi, ``A wlav-based robust hybrid state estimation using circuit-theoretic approach,'' \emph{arXiv preprint arXiv:2011.06021}, 2020.

\bibitem{ckt-GSE}
------, ``A convex method of generalized state estimation using circuit-theoretic node-breaker model,'' \emph{arXiv preprint arXiv:2109.14742}, 2021.

\bibitem{sparsePFref12-SUGAR-opf}
M.~Jereminov, A.~Pandey, and L.~Pileggi, ``Equivalent circuit formulation for solving ac optimal power flow,'' \emph{IEEE Transactions on Power Systems}, vol.~34, no.~3, pp. 2354--2365, 2018.

\end{thebibliography}

\end{document}